\documentclass{article}

\usepackage[numbers,sort&compress]{natbib}
\usepackage[final,main]{neurips_2026}
\usepackage{stp}

\title{In STeP: Speculative Tensor Parallelism for Concurrent Heterogeneous Inference of LLMs}

\author{%
  Viren Luke Radhakrishnan \\
  Advanced Micro Devices, Inc.\\
  \texttt{viren.radhakrishnan@amd.com} \\
  \And
  Dhruva Kashyap\thanks{Author primarily contributed to this work while at the Indian Institute of Science.} \\
  HP AI Lab\\
  \texttt{dhruva.kashyap1@hp.com} \\
  \And
  Pranav K Nayak \\
  Indian Institute of Science\\
  \texttt{pranavk@iisc.ac.in} \\
  \And
  Chiranjib Bhattacharyya \\
  Indian Institute of Science\\
  \texttt{chiru@iisc.ac.in} \\
  \And
  Prakash Raghavendra \\
  Advanced Micro Devices, Inc.\\
  \texttt{prakash.raghavendra@amd.com} \\
}

\begin{document}

\setcounter{footnote}{1}
\maketitle
\setcounter{footnote}{0}

\begin{abstract}
Running dense, open-weight large language models on commercially accessible workstations or single-GPU cloud setups is increasingly desirable due to cost and privacy constraints, particularly on tasks like coding and reasoning. Starting at around 24B parameters, however, they exceed the available GPU VRAM on these setups, forcing reliance on offloading methods that limit throughput, while leaving substantial CPU compute underutilized. Heterogeneous CPU--GPU speculative decoding is the dominant lossless-acceleration framework in this regime, but existing methods are limited by what we refer to as the \textbf{\gap}: their CPU and GPU do not co-execute, their draft is a separate set of weights rather than a subnetwork of the verifier, and their VRAM footprint cannot scale to fill the available budget. We observe that channel-saliency methods induce an ordering on the transformer's FFN channels so that the top-$k$ prefix closely approximates the full output, with graceful degradation as $k$ decreases. Building on this observation, we introduce \textbf{Speculative Tensor Parallelism (\stp)}, a training-free, self-speculative method that extracts a subnetwork of the verifier as a GPU-resident draft, places the remainder on the CPU, and verifies via concurrent CPU and GPU computation, provably preserving the verifier's sampling distribution. Across dense models from 24B to 123B, GPU memory budgets from 32 to 192\gib, and five benchmarks, \stp outperforms \specexec and \subspec by up to $1.6\times$ under greedy decoding and $2.2\times$ at sampling temperature $0.6$, surpasses either tensor parallelism or speculative decoding alone, maximally utilizes the available VRAM, and closes the \gap.\footnote{The official implementation of \stp is available at \url{https://github.com/amd/AMD-PACE}. For fairness, none of PACE's CPU kernel optimizations are enabled in the measurements presented here; the gains we report are therefore attributable to the algorithm alone.}
\end{abstract}

\section{Introduction}
\label{sec:intro}

The largest language models (LLMs) deliver the strongest performance across tasks like coding and reasoning~\citep{li2024infibench}, and there is corresponding demand for running them locally for cost, privacy, and offline use. However, workstations, single-GPU cloud instances, and similar commercially accessible hardware fall short of the GPU memory required to host these models~\citep{svirschevski2024specexec, zhang2024dovetail, wang2025subspec}. To address GPU memory constraints, model weights may be offloaded to CPU memory and transferred to the GPU when needed~\citep{sheng2023flexgen}; inter-device bandwidth limits how fast they can move between the two, capping achievable throughput regardless of available CPU memory. This compounds an existing inefficiency: autoregressive decoding constrains inference, since each token depends on all preceding tokens, limiting parallelism to a single serial chain.

Speculative decoding~\citep{leviathan2023fast, chen2023accelerating} helps compensate for this by having a fast \emph{draft model} propose multiple tokens that a full \emph{verifier} checks in one forward pass; rejection sampling guarantees the output distribution is identical to standard generation. Unlike pruning or quantization, which permanently degrade output quality and worsen on harder tasks~\citep{mekala2025quantlongcontext, liu2025quantreasoning} (see also \cref{app:pruner_comparison}), speculative decoding is lossless. Applying it in this memory-constrained regime requires a separately trained draft model~\citep{svirschevski2024specexec, zhang2024dovetail}, which costs billions of training tokens per verifier and sustained use of high-end accelerators even for a single verifier~\citep{zafrir2025fastdraft}. Such drafts must also match the verifier's tokenizer and fine-tuning state, which the rapid pace of model releases makes infeasible.

Heterogeneous self-speculative methods~\citep{wang2025subspec} sidestep the draft-training problem by deriving the draft from the verifier itself. However, they inherit a more fundamental limitation: at any instant during a generation step, only one device performs useful work, either because the CPU is used only to hold offloaded weights or because the two devices alternate per layer. Any draft weights held separately on the GPU also sit idle during verification. This limits throughput through both wasted compute cycles and reduced VRAM available to the verifier. We refer to this structural inefficiency as the \textbf{\GAP}. The solution necessitates a self-speculative method whose draft is a slice of the verifier itself (so no GPU memory is wasted) and where the CPU and GPU compute concurrently, \emph{in step}, during verify. We call this approach \textbf{Speculative Tensor Parallelism (\stp)}, a training-free method that solves the \gap by extracting a saliency-derived subnetwork as a GPU-resident draft and computing the remainder concurrently on the CPU.

Our main contributions:
\begin{enumerate}[itemsep=2pt, topsep=2pt, leftmargin=*]
    \item \textbf{Extraction of subnetwork drafts:} We exploit the column-wise linearity of the FFN down-projection~\citep{shoeybi2019megatron} to show that an FFN layer admits an exact channel-wise additive decomposition at any split point $k$ (\cref{sec:dynamic_rank}). Rather than splitting arbitrarily, we leverage the saliency-based channel orderings produced by structured pruning methods such as \modhifi~\citep{kashyap2025modhifi} so that the top-$k$ prefix retains the most predictive channels, closely approximating the layer's output distribution with graceful degradation as $k$ decreases. This provides training-free, model-agnostic subnetwork drafts.
    \item \textbf{Quality of subnetwork drafts:} We prove that the rejection rate of speculative sampling is upper-bounded by the square root of the local reconstruction error of a masked FFN layer (\cref{thm:thethm}), providing a principled justification for using saliency-pruned subnetwork drafts. This guarantees the saliency-ordered prefix is a high-quality draft.
    \item \textbf{Speculative Tensor Parallelism for heterogeneous acceleration:} We propose Speculative Tensor Parallelism (\stp), a \emph{self-speculative} inference algorithm inspired by tensor parallelism~\citep{shoeybi2019megatron}, where the GPU-resident channel prefix serves as both the draft model and a disjoint shard of the full model, eliminating the need for any external draft model. The CPU computes the remaining channels concurrently with the GPU draft, and verification recovers the full-model output via channel-wise addition. This closes the \gap directly: the GPU prefix doubles as draft and verifier shard (no idle draft weights), and the CPU computes alongside the GPU rather than serving as storage.
    \item \textbf{Empirical validation across scales:} Across dense models from 24B to 123B, GPU memory budgets from 32 to 192\gib, and five benchmarks, \stp outperforms \specexec~\citep{svirschevski2024specexec} and \subspec~\citep{wang2025subspec} by up to $1.6\times$ under greedy decoding and $2.2\times$ at sampling temperature $0.6$, surpasses either tensor parallelism or speculative decoding alone, maximally utilizes the available VRAM, and closes the \gap.
\end{enumerate}

\section{Preliminaries, Related Work, and Problem Statement}
\label{sec:prelim}

This section reviews prior approaches to memory-constrained LLM inference, frames the structural inefficiency we address, characterizes how prior methods fall short of resolving it, and establishes the notation used in the rest of the paper.

\subsection{Background and Related Work}
\label{sec:prior}

\textbf{Speculative decoding.} Speculative decoding~\citep{leviathan2023fast, chen2023accelerating} accelerates autoregressive generation by having a fast draft model $\mathcal{M}_{\theta_D}$ propose $\gamma$ candidate tokens, which a full verifier model $\mathcal{M}_{\theta_V}$ validates in a single forward pass with rejection sampling guaranteeing identical output distribution. \emph{Self-speculative} methods derive both draft and verifier from the same base model: layer skipping~\citep{zhang2024draft, elhoushi2024layerskip, xia2024swift} executes a subset of transformer layers, while auxiliary prediction heads~\citep{cai2024medusa, li2025eagle} attach lightweight modules for parallel token prediction. \emph{Tree-based} methods~\citep{miao2024specinfer, chen2024sequoia, cai2024medusa, zheng2025pct} produce a branching tree of candidates verified via tree attention masks in a single forward pass, increasing accepted tokens per step at the cost of larger effective batch size. \subspec~\citep{wang2025subspec} extends self-speculation to the memory-constrained offloading setting by generating low-precision substitute layers from the target; the substitute serves as the draft on the GPU while the full-precision target is offloaded to CPU memory and streamed to the GPU during verification.

\textbf{Tensor parallelism.} Tensor parallelism~\citep{shoeybi2019megatron} distributes weight matrices across multiple devices, combining partial results via all-reduce. It targets training and autoregressive inference on homogeneous multi-GPU configurations.

\textbf{Offloading and memory-constrained inference.} \flexgen~\citep{sheng2023flexgen} executes layers on the GPU, but pipelines them across GPU memory, CPU memory, and disk. \specexec~\citep{svirschevski2024specexec} and \specinfer~\citep{miao2024specinfer} combine speculative decoding with offloading: a trained draft model resides permanently on the GPU, while verifier layers are streamed in groups from CPU memory, to the remaining GPU memory, for execution. \dovetail~\citep{zhang2024dovetail} keeps a trained draft head on the GPU and partitions the verifier across the remaining GPU memory and CPU memory. The layers that fall in CPU memory are executed by the CPU. PowerInfer~\citep{song2024powerinfer} takes a finer-grained decomposition: rather than splitting at layer boundaries, it profiles activation locality offline and assigns frequently-activated ``hot'' neurons to the GPU while ``cold'' neurons are computed on the CPU.

\textbf{Structured pruning for LLMs.} Structured pruning removes entire channels from weight matrices. A subset of methods, including \modhifi~\citep{kashyap2025modhifi}, \wandasr~\citep{sun2024wanda}, \slicegpt~\citep{ashkboos2024slicegpt}, and \svdllm~\citep{wang2024svdllm}, produce channel importance scores (i.e., channel-saliency methods) where selecting the top-$k$ channels yields a smaller model that approximates the output of the original. We compare how each method achieves this property in \cref{app:pruner_comparison}.

\subsection{The \GAP}
\label{sec:problem}

LLMs that exceed single-GPU memory must run on a heterogeneous CPU--GPU system: as much of the model as fits runs on the GPU, with the remaining weights offloaded to CPU memory. Speculative decoding (SD)~\citep{leviathan2023fast, chen2023accelerating} is the dominant lossless-acceleration framework in this regime: a draft model proposes tokens for a verifier to validate in parallel; \emph{self-speculative} variants derive the draft from the verifier itself. Existing SD methods adopt one of two patterns: streaming weights from CPU to GPU at runtime (offloading)~\citep{svirschevski2024specexec, wang2025subspec} or alternating layers between the two devices (heterogeneous compute)~\citep{zhang2024dovetail}. They share a fundamental limitation: at any instant during a generation step, only one device performs useful work, and any draft weights held separately on the GPU sit idle during verification. We refer to this structural inefficiency as the \textbf{\gap}.\footnote{The \gap is conceptually similar to the pipeline bubbles studied in pipeline-parallel training~\citep{huang2019gpipe, narayanan2019pipedream}; we use a distinct term because our setting (single-stream, batch-size-one inference) precludes pipeline parallelism, while pipeline bubbles arise in batched training and large-scale serving.}

To close the \gap in the SD context, a method must employ the following:
\begin{enumerate}[label=(\roman*), ref=\roman*, itemsep=2pt, topsep=2pt, leftmargin=*]
    \item \label{cond:concurrent} \textbf{Co-execution.} Execute productive CPU and GPU compute simultaneously within each generation step, which necessarily requires a split along the intermediate dimension of each layer rather than by layer (ruling out cross-layer pipelining).
    \item \label{cond:subnet} \textbf{Subnetwork draft.} Derive the draft as a subnetwork of the verifier itself rather than a separate set of weights; otherwise, the draft weights occupy GPU memory that sits idle at verify time. One might attempt this by placing some transformer layers on the GPU and the rest on the CPU, but layer-level partitioning forces the two devices to execute sequentially; channel-level splitting within a layer is harder, since the GPU shard must double as a high-quality draft of the full model.
    \item \label{cond:budget} \textbf{Maximal VRAM utilization.} At any GPU memory budget, use a near-full fraction (around $90\%$) of the available VRAM, reserving the remainder for the KV cache and activations.
\end{enumerate}
These conditions are jointly necessary for closing the \gap; no prior method satisfies all of them, leaving the corresponding throughput improvements substantially unrealized.

\subsection{Limitations of Existing Approaches}
\label{sec:gaps}

CPU-only inference falls below the ${\sim}4$\,\toksec interactive threshold~\citep{jin2023s3, svirschevski2024specexec}; offloading methods such as \flexgen~\citep{sheng2023flexgen} are PCIe-bandwidth bound and optimize for throughput rather than latency; and self-speculative methods designed for GPUs (LayerSkip~\citep{elhoushi2024layerskip}, Medusa~\citep{cai2024medusa}, EAGLE3~\citep{li2025eagle}) uniformly degrade on CPUs, achieving 0.04--0.96$\times$ of autoregressive baselines (\cref{app:cpu_sd_fail}).

Heterogeneous methods fare better but each violates at least one condition. Applying layer-skipping methods~\citep{zhang2024draft, elhoushi2024layerskip, xia2024swift} to the heterogeneous regime forces the two devices to execute sequentially per layer, violating \emph{co-execution} (\ref{cond:concurrent}). \specexec~\citep{svirschevski2024specexec} and \dovetail~\citep{zhang2024dovetail} fail in the same way: \specexec uses the CPU purely for storage and streams verifier layers to the GPU at runtime, while \dovetail computes its CPU-resident layers but the two devices alternate per layer. Both also rely on a separate trained draft model, violating \emph{subnetwork draft} (\ref{cond:subnet}). \subspec~\citep{wang2025subspec} derives a quantized substitute from the target as its draft, but it is a separate set of weights that sits idle at verify time, violating \emph{subnetwork draft} (\ref{cond:subnet}); its GPU footprint is also fixed by the substitute's size, so any VRAM beyond this budget is unused, violating \emph{maximal VRAM utilization} (\ref{cond:budget}). In all of these methods, the \gap is structural rather than an implementation detail: no augmentation can yield concurrent CPU and GPU compute within a single generation step.

\subsection{Notation}
\label{sec:notation}

We denote $d$-dimensional vectors in lowercase $x \in \R^d$ and an $a \times b$ matrix in uppercase $W \in \R^{a \times b}$. For some natural number $k$, $W[:,:k]$ represents the $a \times k$ sub-matrix of $W$ containing the first $k$ columns of all the rows of $W$, and $W[:k,:]$ denotes the $k \times b$ sub-matrix containing the first $k$ rows and all the columns of $W$. In general, for a binary mask $m \in \{0,1\}^a$, $W[m,:]$ represents the sub-matrix of $W$ formed by retaining row $W[i]$ whenever $m[i]=1$; we similarly define $W[:,m]$. The Total Variation (TV) distance between two probability mass functions $p, q$ over a finite domain is defined as $d_{TV}(p, q) = \nicefrac{1}{2}\sum_i |p(i) - q(i)|$.

We denote a transformer-based LLM as $\mathcal{M}_\theta$ with parameter $\theta \in \R^D$ for $D$ parameters. We denote the probability of the model generating token $i$ given context $x$ as $p_\theta(i \mid x)$. Each transformer layer contains a self-attention module (whose output we write $\text{Attn}_\ell(x)$ and treat as a black box throughout this paper, as \stp does not modify it) and a feed-forward network (FFN). For models using SwiGLU activation, the FFN at layer $\ell$ computes:
\begin{equation}
\ffn_\ell(x) = \wdown \cdot \underbrace{\big(\silu(\wgate \cdot x) \odot (\wup \cdot x)\big)}_{\coloneqq\, \Phi^\ell(x)}
\label{eq:ffn}
\end{equation}
where $\wgate, \wup \in \R^{\dff \times d}$ and $\wdown \in \R^{d \times \dff}$ are per-layer weight matrices, $d$ is the model dimension, and $\dff$ is the intermediate dimension. We drop the layer subscript on both $\ffn$ and the weights when the context is clear. We use $r \in (0, 1]$ to denote the \emph{active ratio} (the fraction of FFN channels retained on the GPU, uniform across all layers) and $k = \lfloor r \cdot \dff \rfloor$ for the corresponding channel count.

\section{Speculative Tensor Parallelism for Closing the \GAP}
\label{sec:method}

\stp adds two things to an off-the-shelf transformer, one offline and one at runtime. Offline (\cref{sec:dynamic_rank}), we reorder each FFN layer's channels by saliency, reusing orderings that structured pruning methods already produce, so that the top-$k$ channels form a prefix closely approximating the full layer. At runtime (\cref{sec:stp}), the GPU holds that prefix and the CPU the remainder, and the two compute concurrently within each generation step, with the GPU prefix also serving as the draft model. \cref{sec:theory} bounds the resulting speculative rejection rate, establishing the prefix as a high-quality draft. The offline step is a one-time transformation of the weights and the split attaches through runtime hooks, so adding \stp to an existing inference framework requires only loading the transformed model and registering the hooks.

Each part targets one of the three conditions for closing the \gap (\cref{sec:problem}). Deriving the draft as a subnetwork of the verifier satisfies \emph{subnetwork draft} (\ref{cond:subnet}); running prefix and residual in parallel within each step satisfies \emph{co-execution} (\ref{cond:concurrent}); and because the split is parameterized by the single channel count $k$, the GPU prefix can be sized to the memory budget at deploy time, satisfying \emph{maximal VRAM utilization} (\ref{cond:budget}).

\begin{figure}[t]
\centering
\includegraphics[width=\linewidth]{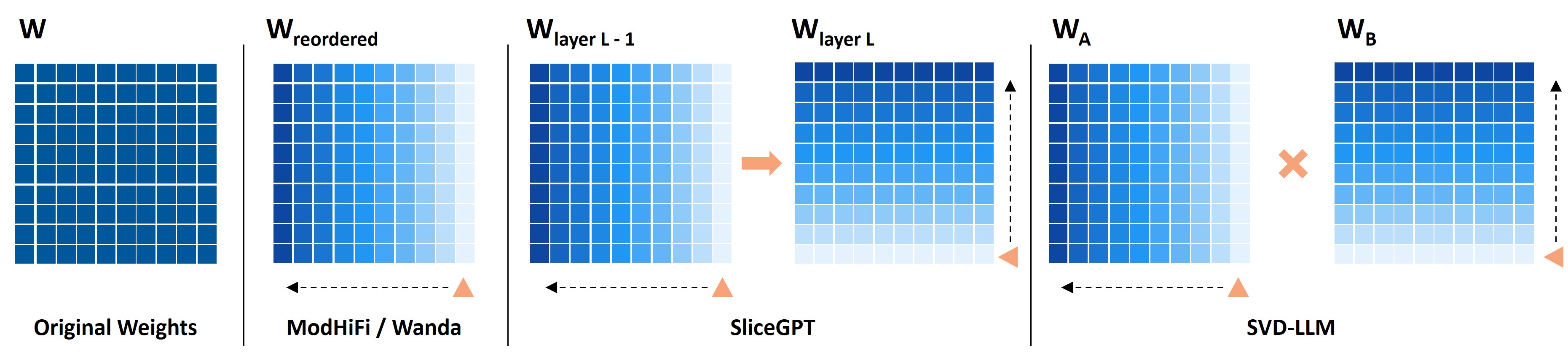}
\caption{Structured pruning methods that enable channel-wise FFN decomposition. \textbf{ModHiFi/Wanda} reorder channels by saliency so the top-$k$ form a contiguous prefix (dashed arrow: saliency-ordered axis; orange triangle: truncation point). \textbf{SliceGPT} applies orthogonal rotations across adjacent layers, concentrating information in leading dimensions. \textbf{SVD-LLM} factorizes each weight matrix into $W_A \times W_B$ via activation-aware SVD.}
\label{fig:pruners}
\end{figure}

\subsection{High Acceptance Rates with Subnetwork Drafts}
\label{sec:theory}

To address the need for training-free drafts with high acceptance rates, we pose the problem of finding \textit{subnetworks} in a model that do so when used as drafts. We first formally define a subnetwork through masking:

\begin{definition}
    Consider the \(\ell^{th}\) FFN layer of a model \(\mathcal{M}_\theta\) with intermediate dimension \(\dff\), where \(\Phi^\ell\) is defined as in \cref{eq:ffn}. For a mask \(m \in \{0,1\}^{\dff}\), define the masked down-projection \(\wdown(m) \in \R^{d \times \dff}\) by
    \[
        \wdown(m)[:, i] = \begin{cases}
            \wdown[:, i] & \text{if } m[i] = 1, \\
            0 & \text{otherwise.}
        \end{cases}
    \]
    The corresponding subnetwork is \(\ffn_\ell'(h) = \wdown(m) \cdot \Phi^\ell(h)\). 
\end{definition}

The core technical challenge is to minimize the rejection rate of a subnetwork as a draft. By \citep[Theorem 3.5]{leviathan2023fast}, the rejection rate of speculative sampling \citep[Algorithm 1]{leviathan2023fast} is the expected TV distance between the draft and the verifier. Therefore, addressing the problem of subnetwork draft creation amounts to solving the following optimization problem:

\begin{equation}
    \min_{m_1,\ldots,m_L\in \{0,1\}^{\dff}} \E_{x\sim P_\mathcal{D}}\!\left[d_{TV}\!\left(p_{\theta_V}(\cdot \mid x),\, p_{\theta'(m_1,\ldots,m_L)}(\cdot \mid x)\right)\right]
    \label{eq:opt}
\end{equation}
where \(\theta_V\) are the parameters of the verifier, \(\theta'(m_1,\ldots,m_L)\) are the parameters of the masked subnetwork (acting as a draft), and the expectation is over contexts \(P_\mathcal{D}\).
However, this binary optimization problem is intractable. The theorem below shows that the expected TV distance between the verifier and a draft with a \emph{single layer} masked is upper-bounded by the square root of the \(\ell_2\) local reconstruction error at that layer, providing a tractable approximation condition for solving \cref{eq:opt}, which \stp applies independently at each of the \(L\) masked layers.

\begin{restatable}{theorem}{theone}
\label{thm:thethm}
    Consider the \(\ell^{th}\) FFN layer of the verifier and let \(\mathcal{M}_{\theta_D}\) be a masked subnetwork of \(\mathcal{M}_{\theta_V}\) with mask \(m\) applied to layer \(\ell\). Then
    \[
        \E_{x\sim P_\mathcal{D}}\!\left[d_{TV}\!\left(p_{\theta_V}(\cdot \mid x),\, p_{\theta'}(\cdot \mid x)\right)\right] \leq \mathcal{O}\!\left(\sqrt{\underbrace{\E_{h}\!\left[\big\|\wdown \cdot \Phi^\ell(h) - \wdown(m) \cdot \Phi^\ell(h)\big\|_2^{\,2}\right]}_{\mathsf{RE}^\ell(m)}}\right),
    \]
    where \(\theta'\) denotes the parameters of the masked model and the expectation of \(h\) is over representations of inputs to layer \(\ell\) and \(P_\mathcal{D}\) is a distribution over contexts.
\end{restatable}

\begin{remark}
    The bound holds under the Lipschitz hypothesis on the verifier used in \citep[Theorem~3.6, Corollary~B.4]{kashyap2025modhifi}; the constant absorbed into \(\mathcal{O}(\cdot)\) is a product of downstream layerwise Lipschitz constants together with a softmax-Lipschitz factor and a vocabulary-size factor.
\end{remark}

A full proof is provided in \cref{app:proof}. \(\mathsf{RE}^\ell(m)\) is commonly referred to as the \(\ell_2\) local reconstruction error in pruning literature \citep{sparsegpt,kashyap2025modhifi}.
Several works develop algorithms that minimize \(\ell_2\) local reconstruction error to achieve structured sparsity, since the objective requires only forward access to data, not gradients of the loss~\citep{kashyap2025modhifi, sparsegpt, sun2024wanda}. However, exact minimization is NP-hard~\citep{natarajan1995sparse}, and existing methods provide tractable heuristics.

Thus, a subnetwork with low layer-wise \(\ell_2\) local reconstruction error is \emph{sufficient} for a low rejection rate, making it a viable choice for a draft model. The bound is a worst-case sufficient condition and is loose by a product of Lipschitz constants; nonetheless, our empirical results in \cref{sec:experiments} show that masks selected to minimize the local reconstruction error achieve consistently high acceptance rates across verifiers, supporting the bound's qualitative prediction. We use this fact to find channel re-orderings from which subnetwork drafts can be constructed. The choice of ordering affects only the acceptance rate: speculative decoding recovers the verifier's output distribution exactly, regardless of the ordering used, so an ordering that yields a larger reconstruction error incurs lower acceptance rates.

\subsection{Subnetwork Drafts via Structured Pruning}
\label{sec:dynamic_rank}

The first component of \stp is an exact channel-wise decomposition of each FFN layer into a saliency-ordered prefix and the remaining channels. We obtain this by repurposing the per-channel importance orderings produced by recent structured pruning methods~\citep{kashyap2025modhifi, sun2024wanda, ashkboos2024slicegpt, wang2024svdllm}. These methods reach the importance ordering through fundamentally different mechanisms (\cref{fig:pruners}): \modhifi and \wandasr compute per-channel saliency scores from calibration activations and reorder the weight matrices in place; \slicegpt applies learned orthogonal rotations across adjacent layers, concentrating information in leading dimensions; \svdllm factorizes each weight matrix into low-rank components ordered by singular value. Despite these differences, all four expose the same contiguous-prefix property: reordering an FFN's channels so that the top-$k$ form a prefix whose output closely approximates the full layer's. \stp exploits this property not to permanently discard channels, but to expose two complementary partitions of the same layer, for use as a draft model (the prefix) and a CPU-executed residual (the remainder). We compare the four methods in \cref{app:pruner_comparison} and select \modhifi as our primary pruner based on its superior quality-sparsity tradeoff.

For FFN layers with element-wise activations (\cref{eq:ffn}), reordering by importance and splitting at channel $k$ decomposes the computation exactly:
\begin{align}
\ffn(x) &= \underbrace{\wdown[:, :k] \cdot \big(\silu(\wgate[:k, :] \cdot x) \odot \wup[:k, :] \cdot x\big)}_{\ffn_{\text{prefix}}(x) \;\text{(top-}k\text{ channels)}} \nonumber \\
&+ \underbrace{\wdown[:, k:] \cdot \big(\silu(\wgate[k:, :] \cdot x) \odot \wup[k:, :] \cdot x\big)}_{\ffn_{\text{remaining}}(x) \;\text{(remaining channels)}}
\label{eq:ffn_split}
\end{align}

The first term uses only the top-$k$ channels and the second uses the remainder. Their sum equals the original FFN output \emph{exactly}.\footnote{Floating-point addition is not associative, so \stp's accumulation order (prefix on GPU, residual on CPU, summed at the end) differs from the native FFN's accumulation order. In BF16 this induces a drift on the order of $10^{-3}$ per layer. While this has no measurable impact on output quality, we study its effects in \cref{app:discussion_correctness}.} While the decomposition holds for \emph{any} channel ordering, the saliency-based orderings from structured pruning concentrate predictive signal in the prefix: the remaining channels contribute minimally to the output distribution, so $\ffn_{\text{prefix}}(x)$ closely approximates $\ffn(x)$. This property is what yields high acceptance rates when the prefix serves as a draft model for speculative decoding.

\subsection{Concurrent CPU--GPU Execution}
\label{sec:stp}

\begin{figure}[t]
\centering
\includegraphics[width=0.90\linewidth]{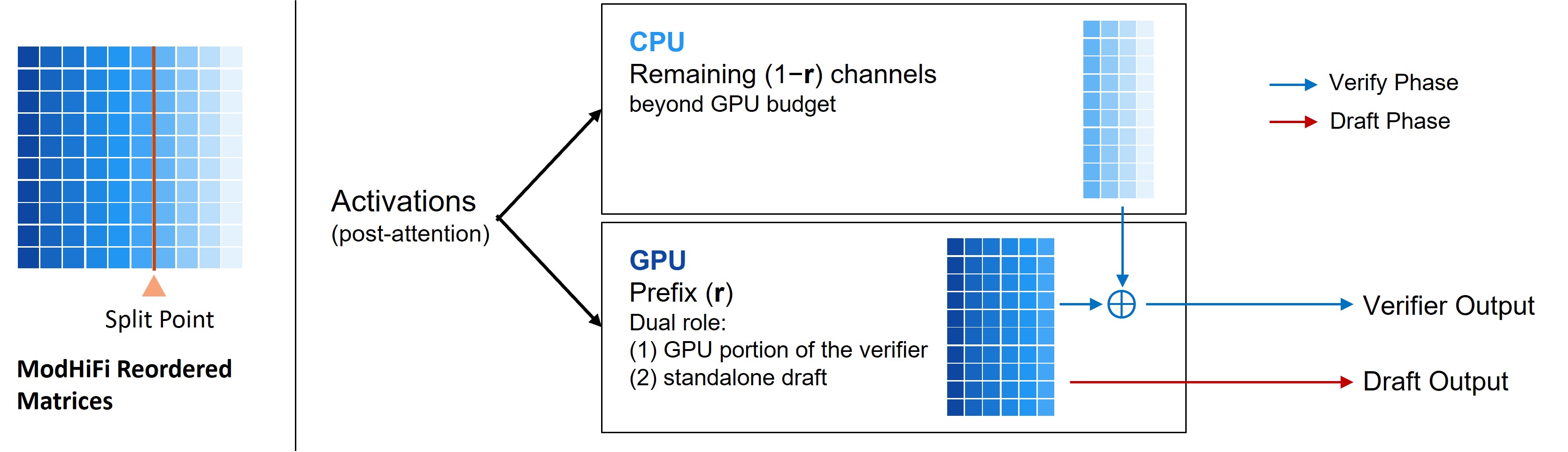}
\caption{Overview of \stp for a single FFN layer. The top-$k$ saliency-ordered channels (active ratio $r$) reside on the GPU and serve as both the draft and the GPU portion of the verifier; the remaining channels reside on the CPU. Their element-wise sum ($\oplus$) recovers the exact verifier output.}
\label{fig:stp}
\end{figure}

The exact decomposition from \cref{eq:ffn_split} suggests a natural CPU--GPU execution strategy: place the top-$k$ channels on the GPU and the remaining channels on the CPU, then exploit the fact that the GPU shard is simultaneously a valid draft model and a shard of the full model. We call this combination \textbf{Speculative Tensor Parallelism (\stp)} (\cref{fig:stp}).

Concretely, \stp places all attention layers (unpruned) and the top-$k$ FFN channels per layer on the \textbf{GPU}, and the bottom-$(\dff - k)$ FFN channels (the remainder) on the \textbf{CPU}. We compute the residual on the CPU as in \dovetail~\citep{zhang2024dovetail}, rather than stream it layer-by-layer to the GPU as in \specexec~\citep{svirschevski2024specexec}, a trade-off contrasted in \cref{app:discussion_offload}.

This partitioning enables two operating modes within each generation step:

\textbf{Draft phase.} The GPU executes the trimmed model (attention + top-$k$ FFN) as an independent draft model, generating a tree of candidate tokens via tree-masked attention~\citep{miao2024specinfer, cai2024medusa}, parameterized by width $W$, depth $D$, and mode $M \in \{\text{narrow}, \text{full}\}$ (\cref{app:discussion_tree}).

\textbf{Verify phase.} For each candidate token sequence, the full model evaluates each token. Attention runs entirely on GPU (it is not pruned; see \cref{app:discussion_attention}). For each FFN layer, the GPU computes $\ffn_{\text{prefix}}(x)$ and the CPU computes $\ffn_{\text{remaining}}(x)$ concurrently (\cref{eq:ffn_split}); their sum recovers the verifier output exactly. Both draft and verify KV caches reside exclusively on the GPU. Combined with the rejection sampling procedure of \citet{leviathan2023fast}, this guarantees that the output distribution is identical to that of standard autoregressive generation.

\cref{alg:stp} states one generation step.

\begin{algorithm}[t]
\caption{\stp: Speculative Tensor Parallelism (one generation step)}
\label{alg:stp}
\begin{algorithmic}[1]
\item[] \textbf{Input:} Draft $\mathcal{M}_{\text{GPU}}$, Residual $\mathcal{R}_{\text{CPU}}$, KV Cache $\{K_i, V_i\}_i$, Config $\mathcal{T} = (W, D, M)$

\STATE Draft Tree $\mathcal{S} \leftarrow \textsc{Speculate}(\mathcal{M}_{\text{GPU}}, \{K_i, V_i\}_i, \mathcal{T})$ \hfill $\triangleright$  \citep[Algorithm 2]{miao2024specinfer}
\item[] where $\mathcal{S} = \{(x_{j, 0:D}, p_j)\}_j$
\STATE \textbf{Initialize} $h_0 \leftarrow \textsc{Embedding}(x_{:, 0:D})$
\STATE \textbf{Verification (run full model on candidate set):} 
\FOR{each layer $\ell = 1, 2, \cdots, L$} 
    \STATE \gpumath{$h_A \leftarrow \text{Attention}_\ell(h_{\ell-1})$}
    \STATE \gpumath{$h_F \leftarrow h_{\ell-1} + h_A$}

    \STATE
    $\left.
    \begin{array}{ll}
        \gpumath{y_{\text{GPU}} \leftarrow \ffn_\ell^{\text{prefix}}(h_F)}
          & \triangleright\ \gpumath{\text{GPU}} \\
        \cpumath{y_{\text{CPU}} \leftarrow \ffn_\ell^{\text{remaining}}(h_F)}
        & \triangleright\ \cpumath{\text{CPU}}
\end{array}
 \right\} \ \textcolor{purple!70!black}{\mathbf{concurrent}}$

    \STATE \gpumath{$h_\ell \leftarrow h_F + y_{\text{GPU}} + y_{\text{CPU}}$}
\ENDFOR
\STATE \gpumath{$Z \leftarrow \textsc{Softmax}(\textsc{LMHead}(h_L))$}
\STATE Accepted Path $\leftarrow \textsc{SpeculativeSampling}(Z, \{p_j\}_j)$ \hfill $\triangleright$ \citep[Section 2.3]{leviathan2023fast}
\STATE \textbf{Update KV Cache:} retain prompt and accepted path; discard rejected branches
\item[] \textbf{Output:} Accepted Path, Updated KV Cache
\end{algorithmic}
\end{algorithm}

The name \emph{Speculative Tensor Parallelism} reflects the connection to tensor parallelism~\citep{shoeybi2019megatron}: \stp partitions each FFN layer along its intermediate dimension, distributing channels across two devices. Unlike conventional tensor parallelism, which targets multi-GPU homogeneous setups, the two shards execute on heterogeneous hardware (GPU prefix and CPU residual), with the GPU prefix simultaneously serving as the draft model. Because the only free parameter is the channel count $k$, the same pre-processed model deploys on any hardware configuration by adjusting the channel cutoff $k$; \cref{app:discussion_budget} derives a closed-form expression for $r$ given a target GPU memory budget.

\section{Experiments}
\label{sec:experiments}

In this section, we evaluate the effectiveness of \stp at concurrent CPU--GPU inference across model scales and hardware tiers, organized around the following questions:
\begin{itemize}[itemsep=2pt, topsep=2pt, leftmargin=25pt]
    \item[\textbf{Q1}] At commercial GPU memory budgets, does \stp outperform leading heterogeneous speculative methods while closing the \gap?
    \item[\textbf{Q2}] Does low reconstruction error permit high acceptance rates?
    \item[\textbf{Q3}] Does \stp's combination of tensor parallelism and heterogeneous speculation outperform each component used alone?
    \item[\textbf{Q4}] Does \stp generalize across model families and hardware scales?
\end{itemize}

\textbf{Setup.} \emph{Hardware.} A server with an \epyc{} CPU and one \instinct{} GPU (288\gib VRAM); all models use BF16 precision. \emph{Models.} The Llama-3.1/3.2~\citep{grattafiori2024llama3herdmodels}, Qwen2.5~\citep{qwen2025qwen25technicalreport}, Qwen3-VL~\citep{bai2025qwen3vltechnicalreport}, Devstral~\citep{rastogi2025devstralfinetuninglanguagemodels, mistral2025devstral2}, and Gemma-4~\citep{google2026gemma4} families. \emph{Benchmarks.} MT-Bench (MT-B)~\citep{zheng2023judgingllmasajudgemtbenchchatbot}, HumanEval (HE)~\citep{chen2021evaluatinglargelanguagemodels}, GSM8K (GSM)~\citep{cobbe2021trainingverifierssolvemath}, Alpaca (Alp)~\citep{taori2023alpaca}, and CNN/DM (CNN)~\citep{hermann2015teachingmachinesreadcomprehend}, spanning coding, reasoning, summarization, and chat, averaging throughput over 20 samples per benchmark, each generating 128 output tokens. Per-model CPU allocations reflect realistic deployment scales; per-target counts and the core-count sweep are in \cref{app:cpu_cores}.

\begin{table}[t]
\caption{\stp vs.\ two offloading baselines (\layersplit, \weightstream) and two heterogeneous speculative methods (\specexec, \subspec) at realistic (model, GPU VRAM) pairs. Mean $\times$ is throughput speedup over CPU-only autoregressive decoding averaged across five Spec-Bench~\citep{xia2024unlockingefficiencylargelanguage} benchmarks. \emph{CON} = performs concurrent CPU and GPU compute during a generation step. \emph{SND} = subnetwork draft, i.e.\ the GPU prefix is itself a subnetwork of the verifier rather than a separate set of weights (separate drafts, including quantized substitutes, occupy GPU memory unused at verify). Bold marks the fastest method within each block at each temperature \(t\).}
\label{tab:main}
\centering
\footnotesize
\setlength{\tabcolsep}{4pt}
\begin{tabular}{@{}l c c l r r l c c c@{}}
\toprule
 & \multicolumn{2}{c}{Budget} & & \multicolumn{2}{c}{Speedup ($\times$)} & \multicolumn{2}{c}{Used} & & \\
\cmidrule(lr){2-3} \cmidrule(lr){5-6} \cmidrule(lr){7-8}
Model & Cores & VRAM (\gib) & Method & $t{=}0$ & $t{=}0.6$ & On GPU & VRAM (\gib) & CON & SND \\
\midrule
                  &    &     & \layersplit  &          2.84 &            -- & \texttt{ngl}=27      & 30.6  & \xmark & --     \\
                  &    &     & \weightstream &         1.29 &            -- & \texttt{ngl}=25     & 30.7  & \xmark & --     \\
                  &    &     & \subspec  & \textbf{5.07} &          3.62 & quantized            & 16.6  & \xmark & \xmark \\
\rowcolor{gray!10}
\cellcolor{white}\multirow{-4}{*}{\shortstack[l]{Devstral-24B\\\tiny BF16: 48\gib}}   & \cellcolor{white}\multirow{-4}{*}{32} & \cellcolor{white}\multirow{-4}{*}{32}  & \stp &          4.59 & \textbf{4.60} & $60\%$\,($r{=}0.60$) &  30.2 & \cmark & \cmark \\
\midrule
                  &    &     & \layersplit  &          3.03 &            -- & \texttt{ngl}=45      & 44.0  & \xmark & --     \\
                  &    &     & \weightstream &         1.46 &            -- & \texttt{ngl}=43     & 44.0  & \xmark & --     \\
                  &    &     & \subspec  &          4.37 &          2.42 & quantized            & 22.6  & \xmark & \xmark \\
                  &    &     & \specexec &          4.71 &          4.46 & \texttt{ngl}=36      & 43.1  & \xmark & \xmark \\
\rowcolor{gray!10}
\cellcolor{white}\multirow{-5}{*}{\shortstack[l]{Qwen2.5-32B\\\tiny BF16: 64\gib}}    & \cellcolor{white}\multirow{-5}{*}{32} & \cellcolor{white}\multirow{-5}{*}{48}  & \stp & \textbf{5.31} & \textbf{5.23} & $70\%$\,($r{=}0.64$) &  43.5 & \cmark & \cmark \\
\midrule
                  &    &     & \layersplit  &          2.04 &            -- & \texttt{ngl}=42      & 71.1  & \xmark & --     \\
                  &    &     & \weightstream &         0.58 &            -- & \texttt{ngl}=40     & 71.1  & \xmark & --     \\
                  &    &     & \subspec  &          4.23 &          2.67 & quantized            & 44.2  & \xmark & \xmark \\
                  &    &     & \specexec &          3.83 &          3.43 & \texttt{ngl}=22      & 71.0  & \xmark & \xmark \\
\rowcolor{gray!10}
\cellcolor{white}\multirow{-5}{*}{\shortstack[l]{Llama-3.1-70B\\\tiny BF16: 140\gib}} & \cellcolor{white}\multirow{-5}{*}{64} & \cellcolor{white}\multirow{-5}{*}{80}  & \stp & \textbf{4.40} & \textbf{4.30} & $50\%$\,($r{=}0.42$) &  71.2 & \cmark & \cmark \\
\midrule
                  &    &     & \layersplit  &          2.93 &            -- & \texttt{ngl}=55      & 91.8  & \xmark & --     \\
                  &    &     & \weightstream &         0.84 &            -- & \texttt{ngl}=53     & 91.8  & \xmark & --     \\
                  &    &     & \subspec  &          4.23 &          2.67 & quantized            & 44.2  & \xmark & \xmark \\
                  &    &     & \specexec &          3.78 &          3.37 & \texttt{ngl}=35      & 91.8  & \xmark & \xmark \\
\rowcolor{gray!10}
\cellcolor{white}\multirow{-5}{*}{\shortstack[l]{Llama-3.1-70B\\\tiny BF16: 140\gib}} & \cellcolor{white}\multirow{-5}{*}{64} & \cellcolor{white}\multirow{-5}{*}{96}  & \stp & \textbf{5.73} & \textbf{5.60} & $65\%$\,($r{=}0.62$) &  92.3 & \cmark & \cmark \\
\midrule
                  &    &     & \layersplit  &          3.83 &            -- & \texttt{ngl}=69      & 184.3 & \xmark & --     \\
                  &    &     & \weightstream &         1.13 &            -- & \texttt{ngl}=67     & 184.4 & \xmark & --     \\
                  &    &     & \subspec  &          4.69 &          4.12 & quantized            & 76.6  & \xmark & \xmark \\
\rowcolor{gray!10}
\cellcolor{white}\multirow{-4}{*}{\shortstack[l]{Devstral-2-123B\\\tiny BF16: 246\gib}} & \cellcolor{white}\multirow{-4}{*}{64} & \cellcolor{white}\multirow{-4}{*}{192} & \stp & \textbf{7.42} & \textbf{7.41} & $75\%$\,($r{=}0.72$) & 185.2 & \cmark & \cmark \\
\bottomrule
\end{tabular}
\end{table}

\phantomsection\label{par:baselines}
\textbf{Baselines.} Two of the methods we compare against are non-speculative \emph{offloading} baselines, which establish trivial ways of running an LLM that exceeds VRAM in the heterogeneous regime. \layersplit keeps the first \texttt{ngl} decoder layers on the GPU and computes the remainder on the CPU, the strategy used by llama.cpp~\citep{gerganov2023llamacpp}; \weightstream keeps the residual layers in CPU memory and streams them to the GPU per forward pass, computing everything on the GPU, as in \flexgen~\citep{sheng2023flexgen}. The other two are the heterogeneous speculative methods defined in \cref{sec:prelim}: \subspec~\citep{wang2025subspec} and \specexec~\citep{svirschevski2024specexec}. An additional comparison against \dovetail~\citep{zhang2024dovetail} is reported in \cref{app:dovetail}.

\cref{tab:main} evaluates dense LLMs at GPU VRAM budgets that match commercially-available GPU products (32, 48, 80, 96, and 192\gib), so the reported rows reflect deployments users actually provision in real-world setups. At each budget, \specexec and \stp select the configuration that best fits; \subspec is reported at its architecture-determined default footprint, which does not depend on the GPU budget; and the two offloading baselines are calibrated to \stp's own measured peak. The full per-benchmark breakdown across every model and every ratio tier is in \cref{app:main_extended}.

\textbf{Configuration.} In \cref{tab:main}, the \emph{On GPU} column lists the per-method configuration: \texttt{ngl} (number of verifier layers kept on the GPU) for \specexec, \layersplit and \weightstream; and for \stp, the approximate share of the model held on the GPU, with the FFN channel ratio $r$ that produces it in parentheses. Mean $\times$ is throughput speedup over CPU-only autoregressive decoding, timed over decode only: prefill is excluded for every method. \stp preparation, per-baseline tuning, and table conventions are in \cref{app:baseline_config}.

\textbf{Results (Q1).} \stp leads on mean throughput at every block at $t{=}0.6$, and at every block except Devstral-24B at $t{=}0$ (full per-benchmark breakdowns in \cref{app:main_extended}). Within each target, the margin over \specexec grows with the fraction of the verifier that fits on the GPU, and \stp avoids \specexec's reliance on a separately trained external draft model; \stp's prefix draft is far larger than such a draft, and \cref{app:discussion_draft_size} shows why that does not dominate the step. At $t{=}0$ both offloading baselines fall below every speculative method in every block: \layersplit reaches $2.04\text{--}3.83\times$ and \weightstream $0.58\text{--}1.46\times$, against \stp's $4.40\text{--}7.42\times$ at the same VRAM. The effects of the \gap are visible across three columns of \cref{tab:main}: CON shows \subspec and \specexec both treat the CPU as storage rather than compute (violating co-execution, \ref{cond:concurrent}); SND shows neither uses a subnetwork of the verifier as draft (\specexec requires an external trained draft, \subspec creates a quantized substitute), so in both cases the draft weights occupy GPU memory unused at verify (violating subnetwork draft, \ref{cond:subnet}); and the VRAM column shows \subspec's footprint stays well below its budget at every tier (violating maximal VRAM utilization, \ref{cond:budget}). \textbf{\stp alone resolves all three}: ticked on both indicators, with verify reusing the GPU prefix and using a near-full fraction of the VRAM budget.

\textbf{Draft quality (Q2).} \cref{tab:sweep} extends the evaluation to ten dense models across four architecture families on Spec-Bench coding prompts, spanning a consumer desktop tier for the 1B--24B targets and the server above for the 31B--123B targets. $\tau$ tracks the active ratio: at $r{=}0.85$ it reaches 2.90/3 (Llama-3.1-70B, essentially saturating the tree depth), and even at the most aggressive setting ($r{=}0.35$ on Llama-3.2-1B) it degrades gracefully to 1.63/4 rather than collapsing. This is an empirical instantiation of \cref{thm:thethm}: \modhifi minimizes the $\ell_2$ local reconstruction error of the masked layer, which the theorem establishes as sufficient for a low speculative rejection rate, predicting low rejection precisely where we observe it. \modhifi outperforms other saliency-based pruners on the same protocol; the pruner comparison and per-depth acceptance breakdowns are in \cref{app:pruner_comparison,app:sweep_acceptance}.

\textbf{Combined effect across architectures (Q3 \& Q4).} \cref{tab:sweep} also reports speedup against tensor parallelism alone (TP) and heterogeneous speculative decoding alone (Het.Spec, GPU draft + CPU verify). Across all ten models and both hardware tiers, \stp outperforms both individually, confirming that the combination outperforms either component: the GPU shard contributes to both drafting and verification, while the CPU-resident remaining channels enable exact output without offloading overhead. \cref{app:discussion_longctx} studies how the margin over the tensor-parallel component behaves as context length grows, and \cref{app:discussion_backbone} compares the two splitting strategies, TP and \layersplit, against each other.

\begin{table}[t]
\caption{Spec-Bench coding performance across desktop and server hardware (per-platform CPU and GPU shown in the table banners). TP, Het.Spec, and \stp columns report speedup ($\times$) over CPU-only autoregressive baseline. Ratio $r$ is the fraction of FFN channels retained on the GPU. $\tau$ is mean accepted tokens per step out of tree depth (four for desktop, three for server). All BF16-size and VRAM values are in \gib.}
\label{tab:sweep}
\centering
\small
\setlength{\tabcolsep}{3.5pt}
\begin{tabular}{@{}l r r r c r r r r c@{}}
\toprule
& & \multicolumn{2}{c}{Budget} & & \multicolumn{3}{c}{Speedup ($\times$)} & \multicolumn{2}{c}{\stp} \\
\cmidrule(lr){3-4} \cmidrule(lr){6-8} \cmidrule(lr){9-10}
Model & BF16 Size & Cores & VRAM & Ratio $r$ & TP & Het.Spec & \textbf{\stp} & VRAM & $\tau$ \\
\midrule
\multicolumn{10}{l}{\textit{Desktop: \ryzen{} + \radeon{} (32\gib)}} \\
\midrule
Llama-3.2-1B      &   2 &  1 &   2 & 0.35 & 2.03 & 1.11 & \textbf{2.09} &   2.1 & 1.63/4 \\
Qwen3-VL-2B       &   4 &  2 &   4 & 0.50 & 2.24 & 1.32 & \textbf{2.50} &   3.9 & 2.11/4 \\
Llama-3.2-3B      &   6 &  4 &   6 & 0.60 & 2.81 & 2.46 & \textbf{4.50} &   5.4 & 3.44/4 \\
Qwen3-VL-4B       &   8 &  6 &   8 & 0.65 & 2.90 & 2.04 & \textbf{3.58} &   7.6 & 2.57/4 \\
Qwen3-VL-8B       &  16 &  8 &  16 & 0.75 & 3.99 & 2.43 & \textbf{5.27} &  14.1 & 2.95/4 \\
Qwen2.5-Coder-14B &  28 &  8 &  24 & 0.70 & 3.72 & 3.16 & \textbf{6.88} &  22.2 & 3.68/4 \\
Devstral-24B      &  48 & 16 &  32 & 0.60 & 2.54 & 2.81 & \textbf{5.62} &  30.1 & 3.06/4 \\
\midrule
\multicolumn{10}{l}{\textit{Server: \epyc{} + \instinct{} (288\gib)}} \\
\midrule
Gemma-4-31B       &  62 & 32 &  48 & 0.55 & 2.30 & 2.27 & \textbf{4.36} &  44.5 & 2.43/3 \\
Llama-3.1-70B     & 140 & 48 & 128 & 0.85 & 4.91 & 3.04 & \textbf{9.22} & 116.2 & 2.90/3 \\
Devstral-2-123B   & 246 & 64 & 192 & 0.70 & 3.31 & 2.96 & \textbf{7.16} & 181.5 & 2.70/3 \\
\bottomrule
\end{tabular}
\end{table}

\section{Conclusion}
\label{sec:conclusion}

We introduced Speculative Tensor Parallelism (\stp), a training-free self-speculative method that closes the \gap by combining a saliency-derived GPU-resident draft with concurrent CPU and GPU execution. Across our evaluation, \stp outperforms recent peer methods while preserving the verifier's sampling distribution exactly.

\textbf{Limitations.} \stp requires transferring intermediate activations between GPU and CPU at every transformer layer, introducing latency proportional to the number of layers and the hidden dimension. Acceptance rates degrade at low active ratios ($r < 0.30$), although tensor parallelism remains beneficial at and below this regime even when draft quality is insufficient for speculation (\cref{app:acceptance_ratios}). The current implementation targets dense transformer architectures; extending \stp to mixture-of-experts models raises distinct considerations that we outline in \cref{app:discussion_moe}. The saliency ordering produced by the pruner is calibration-dependent; a mismatch between the calibration domain and the inference domain may reduce acceptance rates, though the exact verification guarantee is unaffected. This dependence tightens as the prefix narrows and as models deepen (\cref{app:discussion_calibration}). Finally, our evaluation uses a single GPU; extending \stp to multi-GPU heterogeneous configurations remains future work.

\begin{ack}
We gratefully acknowledge the financial and technical support of AMD Research and Advanced Development (RAD). We thank Ramaswamy Govindarajan (IISc) and Arun Ramachandran (AMD) for their insight and assistance in this work. We are also grateful to the reviewers for their valuable feedback, which has significantly improved the content.
\end{ack}

\newpage
\bibliographystyle{plainnat}
\bibliography{references}

\newpage
\appendix
\crefalias{section}{appendix}
\crefalias{subsection}{appendix}

\section*{Appendix}

This appendix is summarized as below.

\begin{enumerate}
    \item \cref{app:proof} details a full proof of \cref{thm:thethm}.
    \item \cref{app:discussion} covers \stp's configuration details, design rationale, and supporting analyses.
    \item \cref{app:main_extended} reports the full per-benchmark breakdown of \cref{tab:main} for all targets at both sampling temperatures.
    \item \cref{app:pruner_comparison} compares four structured pruning methods for their effectiveness as \stp draft-model generators, justifying our selection of \modhifi.
    \item \cref{app:performance_analysis} analyzes how \stp's performance varies across draft ratios, CPU core counts, and tree configurations, and reports per-depth acceptance rates across model scales.
    \item \cref{app:cpu_sd_fail} demonstrates that existing speculative decoding methods, designed for GPUs, uniformly degrade performance when run on CPUs, motivating the need for a heterogeneous approach.
    \item \cref{app:dovetail} reports a comparison of \stp against \dovetail at matched GPU memory.
\end{enumerate}

\newpage

\section{Proof of \texorpdfstring{\cref{thm:thethm}}{Theorem \ref{thm:thethm}}}
\label{app:proof}

In this section, we provide a detailed proof of \cref{thm:thethm}. We restate the theorem for convenience.

\theone*

The argument proceeds in four steps. We bound the squared TV distance by the squared $\ell_2$ distance on the simplex via Cauchy--Schwarz, bound the latter by the squared $\ell_2$ logit discrepancy via the Lipschitzness of softmax, bound the squared logit discrepancy by the local reconstruction error using the local-to-global result of \citet[Theorem~3.6]{kashyap2025modhifi}, and pass from the squared distance to the distance itself by Jensen's inequality.

\begin{proof}
Let $x \sim P_\mathcal{D}$ be a context and let $z(x), \tilde{z}(x) \in \R^V$ denote the verifier and draft logits over the vocabulary of size $V$, so that $p_{\theta_V}(\cdot \mid x) = \sigma(z(x))$ and $p_{\theta'}(\cdot \mid x) = \sigma(\tilde{z}(x))$, where $\sigma$ denotes the softmax. Let $L$ denote the total number of transformer layers, and for each layer $k$, let $L_k$ denote the $\ell_2$-Lipschitz constant of the verifier's transformation from layer $k{-}1$ to layer $k$; let $L_{\mathrm{head}}$ denote the Lipschitz constant of the unembedding (final linear projection to logits). Let $h_\ell(x), \tilde{h}_\ell(x)$ denote the layer-$\ell$ FFN output activations under $\mathcal{M}_{\theta_V}$ and $\mathcal{M}_{\theta_D}$ respectively. Since the mask acts only at the $\ell^{th}$ FFN, the residual streams of the two models coincide at the input to layer $\ell$, and the discrepancy at the output of layer $\ell$ is exactly the FFN reconstruction error:
\begin{equation}\label{eq:layer-gap}
\big\|h_\ell(x) - \tilde{h}_\ell(x)\big\|_2 \;=\; \big\|\wdown \cdot \Phi^\ell(x_\ell) - \wdown(m) \cdot \Phi^\ell(x_\ell)\big\|_2,
\end{equation}
where $x_\ell$ denotes the input to the $\ell^{th}$ FFN under either model.

For any two probability vectors $p, q$, by Cauchy--Schwarz,
\begin{equation}\label{eq:l1-l2}
\|p - q\|_1 \;=\; \sum_{i=1}^V |p_i - q_i| \cdot 1 \;\leq\; \sqrt{V}\,\|p - q\|_2.
\end{equation}
Squaring $d_{TV}(p, q) = \tfrac{1}{2}\|p - q\|_1$ gives
\begin{equation}\label{eq:tv-l2sq}
d_{TV}^{\,2}\!\left(p_{\theta_V}(\cdot \mid x),\, p_{\theta'}(\cdot \mid x)\right) \;\leq\; \tfrac{V}{4}\,\big\|p_{\theta_V}(\cdot \mid x) - p_{\theta'}(\cdot \mid x)\big\|_2^{\,2}.
\end{equation}

By \citep[Proposition~4]{gao2018propertiessoftmaxfunctionapplication}, the softmax map with temperature $T$ is $\tfrac{1}{T}$-Lipschitz with respect to the $\ell_2$ norm, hence
\begin{equation}\label{eq:softmax-lip}
\big\|p_{\theta_V}(\cdot \mid x) - p_{\theta'}(\cdot \mid x)\big\|_2 \;=\; \big\|\sigma(z(x)) - \sigma(\tilde{z}(x))\big\|_2 \;\leq\; \tfrac{1}{T}\,\big\|z(x) - \tilde{z}(x)\big\|_2.
\end{equation}

Squaring and substituting into \eqref{eq:tv-l2sq}:
\begin{equation}\label{eq:tv-logit}
d_{TV}^{\,2}\!\left(p_{\theta_V}(\cdot \mid x),\, p_{\theta'}(\cdot \mid x)\right) \;\leq\; \tfrac{V}{4T^2}\,\big\|z(x) - \tilde{z}(x)\big\|_2^{\,2}.
\end{equation}

Under the Lipschitz hypothesis on the verifier \citep[Corollary~B.4]{kashyap2025modhifi}, layers $\ell{+}1, \ldots, L$ of $\mathcal{M}_{\theta_V}$ and the unembedding are jointly Lipschitz, and the draft uses these same layers. Applying \citet[Theorem~3.6]{kashyap2025modhifi} from layer $\ell$ to the logits,
\begin{equation}\label{eq:l2g}
\big\|z(x) - \tilde{z}(x)\big\|_2 \;\leq\; \Lambda_\ell\,\big\|h_\ell(x) - \tilde{h}_\ell(x)\big\|_2, \qquad \Lambda_\ell \;:=\; L_{\mathrm{head}}\!\!\prod_{k = \ell + 1}^{L} L_k.
\end{equation}

Combining \eqref{eq:layer-gap} and \eqref{eq:l2g}, then squaring,
\begin{equation}\label{eq:logit-re}
\big\|z(x) - \tilde{z}(x)\big\|_2^{\,2} \;\leq\; \Lambda_\ell^{\,2}\,\big\|\wdown \cdot \Phi^\ell(x_\ell) - \wdown(m) \cdot \Phi^\ell(x_\ell)\big\|_2^{\,2}.
\end{equation}

Substituting \eqref{eq:logit-re} into \eqref{eq:tv-logit} and taking expectation over $x \sim P_\mathcal{D}$,
\begin{align*}
\E_x\!\left[d_{TV}^{\,2}\!\left(p_{\theta_V}(\cdot \mid x),\, p_{\theta'}(\cdot \mid x)\right)\right]
&\;\leq\; \tfrac{V\,\Lambda_\ell^{\,2}}{4T^2}\;\E_x\!\left[\big\|\wdown \cdot \Phi^\ell(x_\ell) - \wdown(m) \cdot \Phi^\ell(x_\ell)\big\|_2^{\,2}\right] \\
&\;=\; \tfrac{V\,\Lambda_\ell^{\,2}}{4T^2}\;\mathsf{RE}^\ell(m) \\
&\;=\; \mathcal{O}\!\left(\mathsf{RE}^\ell(m)\right),
\end{align*}
where the final equality absorbs $V$, $T$, $L_{\mathrm{head}}$, and the product $\prod_{k = \ell + 1}^{L} L_k$ into the constant, all of which depend only on the verifier architecture and not on the mask $m$ or the data distribution $P_\mathcal{D}$. The result follows by Jensen's inequality, $\E_x\!\left[d_{TV}\right] \leq \sqrt{\E_x\!\left[d_{TV}^{\,2}\right]}$.
\end{proof}
\section{Discussion}
\label{app:discussion}

This section collects configuration details, design rationale, and supporting analyses for \stp.

\subsection{Baseline configurations}
\label{app:baseline_config}
\emph{Referenced from \cref{sec:experiments}.}

\specexec uses an external trained draft per target: Llama-3.2-1B for Llama-3.1-8B, Qwen2.5-1.5B for Qwen2.5-32B, and Llama-3.1-8B for Llama-3.1-70B. It uses \texttt{max\_budget}${=}512$ for the smallest target and $1024$ for all others, selected from a per-target sweep. \subspec uses the authors' recommended tree depth $48$, top-$k$ length $6$, and draft temperature $0.2$.

The two offloading baselines are sized to \stp's measured peak. Both are reported by their \texttt{ngl}, the number of GPU-resident decoder layers, which for \weightstream means the layers held resident rather than streamed; neither drafts nor speculates, so their SND and $t{=}0.6$ entries are left as ``--''. Both are implemented in our own PyTorch harness rather than by invoking the reference systems, so that all methods share one timing path, one prompt set and one decode-only measurement convention. \weightstream falls below CPU-only decoding on Llama-3.1-70B, reflecting the overhead introduced by the interconnect; \flexgen amortizes each transfer over a large batch, which hides this cost, but every method here is measured at batch size one, where it cannot.

\stp models are prepared with \modhifi via MLP-only reordering (attention layers remain unmodified). The calibration set differs by table: \cref{tab:main} uses a hybrid set of WikiText-2~\citep{merity2016pointersentinelmixturemodels} and StarCoderData~\citep{li2023starcodersourceyou} (512 samples each at sequence length 2048); \cref{tab:sweep} uses StarCoderData only (1024 samples at sequence length 2048). For draft generation, server-tier runs (\cref{tab:main}, and the server rows of \cref{tab:sweep}) use tree configuration $\text{depth}{=}3$, $\text{width}{=}3$, $\text{mode}{=}\text{narrow}$, while desktop-tier runs (the desktop rows of \cref{tab:sweep}) use $\text{depth}{=}4$, $\text{width}{=}2$, $\text{mode}{=}\text{full}$; both are selected from per-target sweeps like the one in \cref{app:tree_config}.

In \cref{tab:main}, the \emph{VRAM} column reports median peak GPU memory across the five benchmarks (per-benchmark spread within ${\pm 6}$\gib). Per-method accepted-token counts ($\tau$) depend on each method's tree structure rather than draft quality alone, and are reported per tier in \cref{app:main_extended}. Every throughput figure in \cref{tab:main,tab:main_extended_t0,tab:main_extended_t06} is a mean over the 20 samples of its benchmark, with a median standard error of $0.3\%$ of the reported value for the CPU-only baseline, $1.3\%$ for \stp, $5.1\%$ for \subspec, $6.3\%$ for \specexec, $0.3\%$ for \layersplit and under $0.1\%$ for \weightstream, and at most $11.9\%$ across all cells.

We do not apply \texttt{torch.compile} to any method, as it introduces a set of software-level optimizations (kernel fusion, graph capture, autotuned launches) whose benefit varies substantially across model architectures and PyTorch releases, and the operations on which our baselines depend (custom CUDA kernels in \specexec, dynamic Python control flow in \subspec and \stp) interact differently with the compilation pipeline. A fair compiled-throughput comparison would therefore require per-method refactoring whose outcome would primarily reflect engineering investment rather than decoding strategy.

For reference, we measured \subspec and \stp under \texttt{mode=default} on Llama-3.1-8B, Qwen2.5-32B and Llama-3.1-70B. Throughput rises by $1.29\text{--}1.48\times$ for \subspec and $1.06\text{--}1.17\times$ for \stp, declining with model size in both. Only the GPU draft is compiled, and on these three targets it is $63\text{--}86\%$ of a \subspec step against $26\text{--}33\%$ of a \stp step, so the same draft-level speedup returns less end to end for \stp. We leave verification uncompiled, as its CPU--GPU co-execution relies on side streams and host-side timing the compiler cannot trace.

\texttt{max-autotune} is impractical for either method. On \subspec it reaches $2.80\times$ over the uncompiled baseline on Llama-3.1-8B, but needs hours of kernel autotuning from a cold cache, making the larger targets infeasible. On \stp it improves only marginally on \texttt{mode=default}, which does not justify the additional compilation cost.

All experiments use PyTorch 2.11.0 on ROCm 7.2 (HIP runtime 7.2.26015), with the in-tree \texttt{amdgpu} kernel driver shipped with Linux 6.8.0-107-generic on Ubuntu 24.04 LTS.

\subsection{Why attention remains on the GPU}
\label{app:discussion_attention}
\emph{Referenced from \cref{sec:method}.}

Splitting within a head is infeasible because $QK^\top$ produces cross terms between device-local components, and softmax over the full score matrix cannot be decomposed independently. Splitting by heads is possible~\citep{shoeybi2019megatron}, but introduces a second synchronization point per layer (doubling PCIe round trips) and leaves the GPU draft model with an arbitrary subset of heads, severely degrading draft quality; unlike FFN channels, attention heads lack a saliency ordering that ensures graceful degradation. Furthermore, FFN parameters constitute the large majority of each layer in modern architectures; even an FFN-style channel-wise split of the attention projections themselves (e.g., decomposing $W_Q$'s output while $K$ and $V$ are served from the GPU-resident cache) would incur the same per-layer sync overhead while contributing only the small remainder to the GPU footprint reduction. The KV cache also belongs entirely to attention and grows with context, while FFN work depends only on how many tokens a step carries. Keeping attention GPU-resident therefore makes \stp's CPU cost independent of sequence length, whereas a head-wise split would place part of the cache in host memory and give the CPU a cost that grows as the sequence lengthens. For these reasons, \stp keeps all attention layers on the GPU.

\subsection{Tree-masked draft generation}
\label{app:discussion_tree}
\emph{Referenced from \cref{sec:stp}.}

During the draft phase, \stp uses tree-masked draft generation~\citep{miao2024specinfer, cai2024medusa}. Rather than running separate forward passes per branch (which would require KV cache duplication) or processing branches in batch (which increases memory), we flatten each depth level into a single batch-size-one sequence and use a tree attention mask to isolate branches.

At each tree depth, all candidate tokens share the same logical \texttt{position\_id} (ensuring correct RoPE encoding) but receive unique physical \texttt{cache\_position} indices (ensuring distinct KV cache slots). The tree attention mask ensures each token attends only to the prompt and its direct ancestors, preventing information leakage between sibling branches. The tree is parameterized by width $W$, depth $D$, and mode $M \in \{\text{narrow}, \text{full}\}$, where narrow reduces width at deeper levels and full maintains constant branching.

After the tree is complete and verification identifies the longest accepted path, we perform a \emph{gather} operation on the KV cache: retaining entries for the prompt and accepted tokens, discarding entries for rejected branches. 

\subsection{CPU compute versus GPU streaming of the residual}
\label{app:discussion_offload}
\emph{Referenced from \cref{sec:method}.}

\stp computes the residual FFN channels on the CPU while the GPU computes the prefix. An alternative is to keep all computation on the GPU and instead stream the residual weights from CPU memory to the GPU layer-by-layer at verification time (layer $\ell$'s residual is prefetched while layer $\ell{-}1$ runs, using a small double-buffered staging area on the GPU). We refer to this alternative as \emph{GPU streaming}; it shares \stp's saliency-based decomposition and draft/verify logic, differing only in where the residual weights execute. The double-buffered layer-streaming mechanism is adapted from \subspec~\citep{wang2025subspec}, which streams full-precision target layers from CPU memory during verification.

\cref{tab:stp_vs_stream} compares \stp against GPU streaming on a small target (Llama-3.1-8B, 16 cores) and a large target (Llama-3.1-70B, 64 cores), at sampling temperature $t{=}0$. Tree configuration ($\text{depth}{=}3, \text{width}{=}3, \text{mode}{=}\text{narrow}$), calibration, ratios, and the sampling seed are held fixed across the two methods. Two regimes emerge.

At 8B, GPU streaming is consistently faster, by about $3\%$ at $r{=}0.43$, $11\%$ at $r{=}0.62$, and $24\%$ at $r{=}0.91$: the residual slice is small enough that a host-to-device transfer completes faster than the CPU's BF16 matmul on the same slice. At 70B the pattern reverses: \stp dominates by $1.53\text{--}2.34\times$, and the gap widens as the VRAM budget shrinks (and the remaining channels grow). Host-to-device bandwidth is fixed by the platform's CPU--GPU interconnect, while CPU matmul throughput scales with allocated cores and vectorization width; for a 70B residual occupying tens of gigabytes per layer, streaming becomes transfer-bound while CPU compute comfortably fits within the per-layer budget set by the concurrent GPU prefix computation.

Two caveats apply. First, the tree configuration we use was selected for \stp (\cref{app:tree_config}); deeper or wider trees could in principle hide more host-to-device traffic behind compute, but in our runs the extra draft-step cost outweighed any gain at deeper trees. A thorough exploration of tree designs that exploit streaming is out of scope here, and we leave it to methods whose architecture intrinsically requires streaming (e.g., \specexec~\citep{svirschevski2024specexec}, \subspec~\citep{wang2025subspec}) or to future work. Second, in deployments where the CPU is a significant bottleneck (few cores, no BF16 matmul acceleration), GPU streaming remains a viable fallback within the same saliency-based framework: it preserves the draft and the exact-verification guarantee while sidestepping CPU compute entirely. We therefore adopt CPU compute as \stp's default and position GPU streaming as a complement for CPU-constrained deployments.

\begin{table}[t]
\caption{\stp (CPU compute on the residual) vs.\ GPU streaming (residual weights streamed from CPU memory to the GPU layer-by-layer via a double-buffered staging area). Both methods share the saliency-based decomposition, the draft tree configuration, and the exact-verification procedure; they differ only in where the residual executes. Numbers are at $t{=}0$; $\times$ is speedup over the CPU-only autoregressive baseline, $\tau$ is accepted tokens per speculative step. VRAM is the median peak across the five benchmarks, in \gib. Bold marks the faster of the two methods within each ratio on the mean $\times$ column.}
\label{tab:stp_vs_stream}
\centering
\scriptsize
\setlength{\tabcolsep}{3pt}
\begin{tabular}{@{}l l l c r r r r r r r r r r r r@{}}
\toprule
 & & \multicolumn{2}{c}{Used} & \multicolumn{2}{c}{MT-B} & \multicolumn{2}{c}{HE} & \multicolumn{2}{c}{GSM} & \multicolumn{2}{c}{Alp} & \multicolumn{2}{c}{CNN} & \multicolumn{2}{c}{Mean} \\
\cmidrule(lr){3-4} \cmidrule(lr){5-6}\cmidrule(lr){7-8}\cmidrule(lr){9-10}\cmidrule(lr){11-12}\cmidrule(lr){13-14}\cmidrule(lr){15-16}
Target & Method & On GPU & VRAM & $\times$ & $\tau$ & $\times$ & $\tau$ & $\times$ & $\tau$ & $\times$ & $\tau$ & $\times$ & $\tau$ & $\times$ & $\tau$ \\
\midrule
\multirow{6}{*}{\shortstack[l]{L3.1-8B\\\tiny 16\gib\\\tiny 16 cores}}
  & \multirow{3}{*}{\stp}          & $55\%$\,($r{=}0.43$) &  9.4 & 2.88 & 1.51 & 3.80 & 2.66 & 3.29 & 2.17 & 3.02 & 1.47 & 3.45 & 1.94 & 3.29 & 1.95 \\
  &                                & $70\%$\,($r{=}0.62$) & 11.5 & 4.07 & 2.07 & 4.40 & 2.83 & 4.29 & 2.61 & 4.04 & 2.14 & 4.84 & 2.48 & 4.33 & 2.43 \\
  &                                & $85\%$\,($r{=}0.91$) & 14.5 & 6.74 & 2.81 & 6.55 & 2.98 & 7.47 & 2.93 & 7.43 & 2.77 & 6.96 & 2.86 & 7.03 & 2.87 \\
\cmidrule(l){2-16}
  & \multirow{3}{*}{GPU streaming} & $55\%$\,($r{=}0.43$) &  9.8 & 2.93 & 1.50 & 3.89 & 2.68 & 3.47 & 2.16 & 3.02 & 1.47 & 3.59 & 1.98 & \textbf{3.38} & 1.96 \\
  &                                & $70\%$\,($r{=}0.62$) & 11.7 & 4.38 & 2.07 & 5.12 & 2.86 & 4.86 & 2.61 & 4.54 & 2.13 & 5.18 & 2.48 & \textbf{4.81} & 2.43 \\
  &                                & $85\%$\,($r{=}0.91$) & 14.5 & 8.46 & 2.80 & 8.89 & 2.98 & 8.68 & 2.93 & 8.44 & 2.72 & 9.25 & 2.87 & \textbf{8.74} & 2.86 \\
\midrule
\multirow{6}{*}{\shortstack[l]{L3.1-70B\\\tiny 140\gib\\\tiny 64 cores}}
  & \multirow{3}{*}{\stp}          & $50\%$\,($r{=}0.42$) &  71.2 & 4.18 & 2.36 & 4.50 & 2.75 & 4.46 & 2.67 & 4.04 & 2.28 & 4.43 & 2.60 & \textbf{4.32} & 2.53 \\
  &                                & $65\%$\,($r{=}0.62$) &  92.3 & 5.73 & 2.72 & 5.88 & 2.92 & 5.77 & 2.88 & 5.26 & 2.66 & 5.77 & 2.82 & \textbf{5.68} & 2.80 \\
  &                                & $80\%$\,($r{=}0.82$) & 113.4 & 7.92 & 2.88 & 7.92 & 2.97 & 7.81 & 2.93 & 7.41 & 2.86 & 7.60 & 2.90 & \textbf{7.73} & 2.91 \\
\cmidrule(l){2-16}
  & \multirow{3}{*}{GPU streaming} & $50\%$\,($r{=}0.42$) &  72.8 & 1.79 & 2.36 & 1.93 & 2.75 & 1.92 & 2.67 & 1.68 & 2.24 & 1.90 & 2.58 & 1.85 & 2.52 \\
  &                                & $65\%$\,($r{=}0.62$) &  93.3 & 2.79 & 2.70 & 2.89 & 2.93 & 2.89 & 2.86 & 2.60 & 2.69 & 2.87 & 2.82 & 2.81 & 2.80 \\
  &                                & $80\%$\,($r{=}0.82$) & 113.9 & 5.10 & 2.87 & 5.13 & 2.96 & 5.15 & 2.94 & 4.81 & 2.83 & 5.07 & 2.91 & 5.05 & 2.90 \\
\bottomrule
\end{tabular}
\end{table}

\subsection{Choosing the active ratio}
\label{app:discussion_budget}
\emph{Referenced from \cref{sec:method}.}

The single parameter controlling \stp's memory footprint is the active ratio $r$. Given a target GPU memory budget $B$ (in bytes), the ratio is determined by:
\begin{equation}
r = \min\!\left(1,\; \frac{B - M_{\text{attn}} - M_{\text{embed}} - M_{\text{kv}}}{M_{\text{ffn}}}\right)
\label{eq:ratio}
\end{equation}
where $M_{\text{attn}}$ is the size of all attention parameters, $M_{\text{embed}}$ accounts for embedding and output head, $M_{\text{kv}}$ is KV cache overhead, and $M_{\text{ffn}}$ is the total FFN parameter size. The cap at $1$ is reached once the budget admits every FFN channel, at which point the model is entirely GPU-resident and there is no CPU residual left to compute. At the other end, \stp requires $B > M_{\text{attn}} + M_{\text{embed}} + M_{\text{kv}}$: attention and the embeddings are never split (\cref{app:discussion_attention}), so a budget that cannot hold them admits no valid $r$. The same pruned model serves any GPU: a 2\gib mobile GPU uses $r{=}0.35$ when running a 1B model in BF16, while a 192\gib datacenter GPU uses $r{=}0.70$ when running a 123B model in BF16, allowing for the model and its KV cache to reasonably fit in memory (see \cref{tab:sweep}). The ratio $r$ is the sole knob controlling the CPU--GPU tradeoff: higher $r$ places more computation on the GPU (faster verify, less work on remaining channels) but requires more VRAM.

\subsection{Draft size and draft quality}
\label{app:discussion_draft_size}
\emph{Referenced from \cref{sec:experiments}.}

The GPU-resident channel prefix that \stp uses as its draft model is much larger than the sub-1B external drafts commonly paired with heterogeneous methods (e.g., Llama-3.2-1B as the draft for Llama-3.1-70B). At $r{=}0.62$, the \stp ``draft'' for Llama-3.1-70B has a GPU footprint of $\sim 92\gib$ (\cref{tab:main}), roughly $45\times$ the ${\sim}2\gib$ of a 1B external draft in BF16. A natural concern is that this larger draft would dominate the speculative step and erase the benefit of speculation. We show that it does not, for three complementary reasons.

\paragraph{1. Draft inference cost scales sublinearly with parameter count.}
Autoregressive decoding of a single token on a GPU is bandwidth-bound up to very large batch sizes, and small models pay a disproportionate share of fixed per-step overhead (kernel launches, Python dispatch, etc.). \cref{tab:gpu_draft_speed} reports the ratio of GPU autoregressive throughputs on MT-Bench for Llama-3.2-1B, Llama-3.1-8B, and Llama-3.1-70B on our server (BF16, single \instinct{}, batch size one), normalized to the 1B model. A $70\times$ parameter increase from 1B to 70B produces only a $5.6\times$ slowdown, so the real cost of drafting with a larger model is much smaller than the parameter ratio suggests.

\begin{table}[t]
\caption{Relative autoregressive decoding throughput on a single \instinct{} GPU (BF16, MT-Bench, batch size one), normalized to Llama-3.2-1B. Parameter scaling is highly sublinear: a $70\times$ parameter increase produces only a $5.6\times$ slowdown.}
\label{tab:gpu_draft_speed}
\centering
\small
\setlength{\tabcolsep}{6pt}
\begin{tabular}{@{}l r r@{}}
\toprule
Model          & Params & Slowdown vs 1B \\
\midrule
Llama-3.2-1B   &    1B & $1.0\times$ \\
Llama-3.1-8B   &    8B & $2.1\times$ \\
Llama-3.1-70B  &   70B & $5.6\times$ \\
\bottomrule
\end{tabular}
\end{table}

\paragraph{2. Draft is only a fraction of the per-step budget.}
Each speculative decoding step consists of a draft phase (propose a tree of candidate tokens) and a verify phase (run the full model over the tree). In \stp, draft runs only on the GPU-resident prefix while verify runs the GPU prefix concurrently with the CPU residual. Because verify touches the full model whereas draft touches only the prefix, verify dominates at practical ratios: \cref{tab:draft_step_fraction} reports the per-step breakdown on MT-Bench. Draft accounts for $20\text{--}38\%$ of per-step latency at all but the largest prefix, where it reaches $51\%$ and the remaining CPU work is negligible. A proportional change in draft cost translates to only a fractional change in end-to-end throughput.

\begin{table}[t]
\caption{\stp per-step latency breakdown on MT-Bench for Llama-3.1-8B (16 cores) and Llama-3.1-70B (64 cores), at the three ratios reported in \cref{tab:main_extended_t0}. Reported as draft's share of per-step latency and the verify-to-draft ratio. Draft is a minority of the step across practical ratios.}
\label{tab:draft_step_fraction}
\centering
\small
\setlength{\tabcolsep}{8pt}
\begin{tabular}{@{}l c r r@{}}
\toprule
Model & Ratio $r$ & Draft \% of step & Verify / Draft \\
\midrule
\multirow{3}{*}{Llama-3.1-8B}
  & 0.43 & 26\% & $2.8\times$ \\
  & 0.62 & 32\% & $2.1\times$ \\
  & 0.91 & 51\% & $1.0\times$ \\
\midrule
\multirow{3}{*}{Llama-3.1-70B}
  & 0.42 & 20\% & $3.9\times$ \\
  & 0.62 & 25\% & $3.0\times$ \\
  & 0.82 & 38\% & $1.6\times$ \\
\bottomrule
\end{tabular}
\end{table}

\paragraph{3. A stronger draft raises acceptance, amortizing verify over more output tokens.}
The utility of a single speculative step is $\alpha\gamma + 1$ accepted tokens, where $\alpha$ is the acceptance rate and $\gamma$ the tree size. A draft that more accurately reproduces the verifier's output distribution produces more accepted tokens per step, amortizing the verify cost over a larger output. \stp's saliency-derived prefix is, by construction, the top-$k$ channels of the verifier itself; depth-0 acceptance is at least $82\%$ for $r \geq 0.60$ and approaches saturation at high ratios ($99\%$ for Llama-3.1-70B at $r{=}0.85$; see \cref{tab:sweep_acceptance}). A carefully matched external trained draft can also reach high acceptance: on MT-Bench, Llama-3.2-1B paired with Llama-3.1-70B achieves $\tau = 2.87$ accepted tokens per step in our measurement, comparable to \stp's $\tau = 2.72$ on the same benchmark ($r{=}0.62$; \cref{tab:main_extended_t0}). The advantage of the saliency-derived draft is that this alignment comes from the pruning ordering and is available for any target for which a structured-pruned prefix can be produced, without requiring that a dedicated sub-1B draft model has been trained for the specific verifier and its tokenizer.

Together, these three effects explain why \stp's substantially larger draft does not degrade throughput relative to methods that rely on a small external draft: draft cost grows slowly with model size, draft occupies only a minority of the step, and the stronger prefix-derived draft raises acceptance enough to offset whatever extra compute it introduces.

\subsection{Extension to mixture-of-experts architectures}
\label{app:discussion_moe}
\emph{Referenced from \cref{sec:conclusion}.}

The channel decomposition extends to mixture-of-experts (MoE) architectures without modification: each expert is a SwiGLU FFN, so assigning its top-$k$ channels to the GPU and its residual to the CPU recovers that expert's output exactly by the additivity argument of \cref{eq:ffn_split}, and the router is unaffected by the split. Three properties of MoE nonetheless limit the effectiveness of speculative CPU--GPU execution.

First, verification is more costly relative to autoregressive decoding than in the dense case. A single decoded token activates only a small subset of experts, whereas verifying several tokens simultaneously activates the union of the subsets they individually select, so the cost scales with the number of tokens verified rather than remaining at the sparse per-token cost. Second, acceptance degrades: during drafting the router observes prefix-only activations and may therefore select different experts than the full model would. This reduces the number of accepted tokens, but not correctness, as rejection sampling continues to recover the full-model distribution. Third, the decomposition yields a smaller benefit than in the dense case. Since only a fraction of the experts is active for any given token, the CPU-resident residual performs correspondingly less work than in a dense model of comparable size, leaving less computation for co-execution to overlap; assigning whole high-utilization experts to the GPU is likely to be more effective than partitioning every expert across both devices.

These effects are not specific to \stp and would apply to comparable speculative methods on MoE targets. Supporting MoE therefore requires a different placement and speculation strategy, not a direct application of the one presented here, which we regard as beyond the scope of this work.

\subsection{Output correctness}
\label{app:discussion_correctness}
\emph{Referenced from \cref{sec:method}.}

Splitting an FFN layer changes its accumulation order: the GPU sums the prefix, the CPU the residual, and the two are added at the end, where the unsplit layer accumulates in one pass. BF16 carries an 8-bit significand, so its unit roundoff of $2^{-8} \approx 4 \times 10^{-3}$ sets the scale of the resulting discrepancy. The effects are arithmetic rather than algorithmic; both split and unsplit compute the same function, so BF16 divergence reflects tie-breaking between near-equal logits.

In FP32, the full model, the tensor-parallel split and \stp emit identical token sequences across the targets tested: ten of ten prompts word-for-word and $100.0\%$ of positions, across all three pairwise comparisons.

\begin{table}[t]
\caption{Quality of the verified \stp output against the unsplit model. Perplexity, top-1 agreement and mean total-variation distance are \emph{teacher-forced}: both models receive the same tokens at every position, so distributions are compared under identical context and divergence cannot accumulate. Perplexity on WikiText-2; GSM8K is generative (500 samples, greedy).}
\label{tab:output_correctness}
\centering
\small
\setlength{\tabcolsep}{5pt}
\begin{tabular}{@{}l c r r r r r r@{}}
\toprule
& & \multicolumn{2}{c}{Perplexity} & \multicolumn{2}{c}{GSM8K (\%)} & \multicolumn{2}{c}{Next-token} \\
\cmidrule(lr){3-4} \cmidrule(lr){5-6} \cmidrule(lr){7-8}
Model & $r$ & Full & \stp & Full & \stp & Top-1 (\%) & Mean TV \\
\midrule
Devstral-24B    & 0.60 & 6.8240 & 6.8239 & 89.2 & 88.8 & 99.00 & 0.0085 \\
Llama-3.1-70B   & 0.62 & 3.7458 & 3.7487 & 90.8 & 90.4 & 98.78 & 0.0133 \\
Devstral-2-123B & 0.72 & 2.6327 & 2.6326 & 93.2 & 92.8 & 99.32 & 0.0069 \\
\bottomrule
\end{tabular}
\end{table}

In BF16 (\cref{tab:output_correctness}), perplexity is unchanged to three decimal places on two of the three targets, task accuracy moves by at most $0.4$ points, and the two variants agree on the top-1 token at $98.8\text{--}99.3\%$ of positions, with mean total-variation distance below $0.014$.

\begin{table}[t]
\caption{Exact-token match against the unsplit model under free-running greedy decoding (MT-Bench, ten prompts, $t{=}0$, 128 new tokens). \emph{Exact} counts prompts whose continuation is word-for-word identical; \emph{tokens} is the fraction of matching positions. TP is the same channel split with speculation disabled.}
\label{tab:exact_match}
\centering
\small
\setlength{\tabcolsep}{6pt}
\begin{tabular}{@{}l c r r r r@{}}
\toprule
& & \multicolumn{2}{c}{TP} & \multicolumn{2}{c}{\stp} \\
\cmidrule(lr){3-4} \cmidrule(lr){5-6}
Model & $r$ & Exact & Tokens (\%) & Exact & Tokens (\%) \\
\midrule
Devstral-24B    & 0.60 & 9/10 & 99.0 & 6/10 & 91.3 \\
Llama-3.1-70B   & 0.62 & 6/10 & 77.1 & 4/10 & 68.8 \\
Devstral-2-123B & 0.70 & 8/10 & 87.8 & 7/10 & 91.1 \\
\bottomrule
\end{tabular}
\end{table}

Under free-running decoding, each variant is fed the tokens it produced itself.\footnote{Free-running greedy decoding is input dependent: once the two variants emit a different token they are no longer being fed the same input, and the number of mismatched positions increases for reasons unrelated to the split. These counts are one sample over ten prompts, not a stable estimate.} Exact-match rates (\cref{tab:exact_match}) fall well below the per-position figures because $99\%$ agreement compounds over 128 tokens. Both variants are affected; in most cases the wider gap for \stp reflects its tree verification perturbing the accumulation order slightly more than the single-token split used by TP.

\subsection{Effect of calibration}
\label{app:discussion_calibration}
\emph{Referenced from \cref{sec:conclusion}.}

\stp inherits its channel ordering from the selected pruner (\modhifi here), which derives it from a calibration set. We vary that ordering over six settings, holding the model, the split and the tree fixed, and evaluate each on Spec-Bench coding prompts (ten samples, 128 new tokens, greedy, tree depth three). The first three are calibrated: \textbf{proper} in-domain on code, matching the evaluation; \textbf{hybrid} on WikiText and code jointly, the setting used elsewhere in this paper; and \textbf{mismatch} out-of-domain on WikiText alone. The remaining three are not: \textbf{natural} leaves channels in the order the checkpoint ships with, \textbf{random} permutes them, and \textbf{reverse} places the least salient first, a pathologically bad setting rather than anything a calibration failure would produce.

\begin{table}[t]
\caption{Speedup over the tensor-parallel backbone under six channel orderings, with accepted tokens per step (out of three) in parentheses. Spec-Bench coding, ten samples, greedy, tree depth three. Values below $1.00$ indicate that speculation is not beneficial and \stp should fall back to the TP backbone.}
\label{tab:calibration}
\centering
\small
\setlength{\tabcolsep}{4.5pt}
\begin{tabular}{@{}l c c c c c c@{}}
\toprule
& \multicolumn{3}{c}{Qwen2.5-Coder-14B} & \multicolumn{3}{c}{Devstral-2-123B} \\
\cmidrule(lr){2-4} \cmidrule(lr){5-7}
Ordering & $r{=}0.3$ & $r{=}0.5$ & $r{=}0.7$ & $r{=}0.3$ & $r{=}0.5$ & $r{=}0.7$ \\
\midrule
Proper    & 1.94 (1.9) & 2.01 (2.4) & 1.74 (2.7) & 1.43 (0.7) & 2.44 (2.2) & 2.37 (2.7) \\
Hybrid    & 1.81 (1.7) & 1.79 (2.1) & 1.73 (2.7) & 1.39 (0.6) & 2.42 (2.2) & 2.27 (2.7) \\
Mismatch  & 1.52 (1.2) & 1.67 (1.8) & 1.65 (2.5) & 0.99 (0.1) & 2.09 (1.7) & 2.25 (2.6) \\
\midrule
Natural   & 1.34 (0.9) & 1.76 (2.0) & 1.75 (2.8) & 0.87 (0.0) & 0.83 (0.0) & 2.28 (2.6) \\
Random    & 0.76 (0.1) & 1.93 (2.3) & 1.76 (2.7) & 0.88 (0.0) & 0.99 (0.2) & 2.01 (2.1) \\
Reverse   & 0.74 (0.0) & 0.65 (0.0) & 0.58 (0.0) & 0.90 (0.1) & 0.83 (0.0) & 0.72 (0.1) \\
\bottomrule
\end{tabular}
\end{table}

Two regimes are visible in \cref{tab:calibration}. At $r{=}0.7$ the ordering is nearly irrelevant: every setting except reverse reaches $1.65\text{--}1.76\times$ on the 14B and $2.0\text{--}2.4\times$ on the 123B. Retaining $70\%$ of the channels leaves sufficient redundancy that the choice of which $70\%$ has little effect. As the prefix narrows, this tolerance disappears, and it disappears faster at scale. At $r{=}0.3$ the uncalibrated 14B still returns $1.34\times$, whereas the uncalibrated 123B accepts no draft tokens at all and falls below its own backbone, at $0.87\times$ and $0.83\times$ for $r{=}0.3$ and $r{=}0.5$ against $1.43\times$ and $2.44\times$ with in-domain calibration. Deeper models compound the per-layer approximation error that \cref{thm:thethm} bounds, so the ratio at which an arbitrary prefix remains a usable draft rises with depth.

Calibration is therefore not a precondition for \stp, but it determines how far the prefix can be shrunk. Domain match allows the smallest usable prefixes: calibrating out-of-domain costs $0.34\text{--}0.44\times$ at low ratios and almost nothing at $r{=}0.7$, but on the 123B at $r{=}0.3$ it is the difference between $1.43\times$ and $0.99\times$. Reverse ordering, which no calibration procedure practically produces, is the one setting that fails uniformly and marks the baseline at which speculation should be disabled in favour of the backbone.

\subsection{Behaviour at long context}
\label{app:discussion_longctx}
\emph{Referenced from \cref{sec:experiments}.}

In order to characterize the impact of long context on \stp performance, we compare against the tensor-parallel backbone as a fair baseline: it is the same channel split with speculation disabled, so GPU footprints match and the ratio isolates the contribution of speculation.

We study this on Qwen2.5-32B-Instruct, which uses full attention, so both KV size and per-step attention cost grow linearly with context. Contexts are consecutive CNN/DM articles concatenated to the stated length followed by a summarization request, eight documents per cell, 48 decoded tokens, greedy, 32 CPU cores, tree depth 3. We lift the emulated VRAM budget used in \cref{tab:main} so the KV cache may occupy the whole GPU, as the question here is how the method behaves as context grows rather than under a particular budget.

\begin{table}[t]
\caption{\stp throughput relative to its tensor-parallel backbone as context grows. Values above $1.00$ indicate that speculation is beneficial. Qwen2.5-32B-Instruct, eight CNN/DM documents per cell, 48 decoded tokens, greedy.}
\label{tab:longctx}
\centering
\small
\setlength{\tabcolsep}{7pt}
\begin{tabular}{@{}l c c c c c c@{}}
\toprule
& \multicolumn{6}{c}{Context length} \\
\cmidrule(lr){2-7}
Ratio & 1K & 2K & 4K & 8K & 16K & 30K \\
\midrule
$r{=}0.6$ & 1.85 & 1.92 & 1.72 & 1.51 & 1.23 & 0.99 \\
$r{=}0.5$ & 1.86 & 1.88 & 1.75 & 1.68 & 1.28 & 1.05 \\
$r{=}0.4$ & 1.76 & 1.90 & 1.68 & 1.50 & 1.40 & 1.06 \\
$r{=}0.3$ & 1.59 & 1.61 & 1.45 & 1.32 & 1.24 & 1.03 \\
\bottomrule
\end{tabular}
\end{table}

\cref{tab:longctx} shows the margin narrowing from $1.6\text{--}1.9\times$ at short context to parity at 30K, though the context length at which this occurs is model-dependent. Draft quality is not the cause: accepted tokens per step show no systematic decline, remaining within $9\%$ of their 1K value at 30K at every ratio, with intermediate variations. The cost of speculating is what grows. Between 1K and 30K at $r{=}0.5$, the draft phase lengthens by a factor of $4.6$ while verification grows by $1.4$, since the draft executes one pass per tree level over the entire cache and so incurs the context cost several times per step where the backbone incurs it once. The CPU residual is unaffected, its work being determined by the number of tokens the tree carries rather than by sequence length.

Two effects therefore bound \stp at long context, and both admit remedies outside the scope of this work. The first is the growth in draft cost above. Whether speculation remains beneficial is observable at run time, so it can be disabled beyond a context threshold characteristic to the model, leaving backbone throughput as a lower bound; token-pruning methods that bound the attended cache~\citep{zhang2023h2o, xiao2024streamingllm, ramachandran2026equip} may alternatively be applied to limit this growth. The second is that the KV cache and the GPU-resident prefix compete for the same memory, so a fixed budget admits a smaller $r$ as context grows. Since the decomposition is exact at any $r$, channels may be evicted to CPU memory as the cache expands, trading prefix width (and with it draft accuracy) for cache capacity. Acceptance does fall as $r$ decreases (\cref{app:acceptance_ratios}), so it supplies the signal for how far this may be taken. Which channels to evict need not be decided uniformly across layers: non-uniform layerwise sparsity allocations~\citep{yin2024owl, lu2024alphapruning} transfer directly to this setting, though we do not evaluate them here.

\subsection{Tensor parallelism versus layer-split offloading}
\label{app:discussion_backbone}
\emph{Referenced from \cref{sec:experiments}.}

Tensor parallelism and layer splitting are the two standard ways of distributing a model that exceeds VRAM across devices. \stp adopts the former, partitioning every FFN layer so that both devices compute within the same step; \layersplit adopts the latter, assigning whole layers to each device so that only one computes at a time. We therefore evaluate both without speculation, comparing the two partitioning strategies in isolation.

\begin{table}[t]
\caption{TP and \layersplit compared in isolation, with speculation disabled, at the configurations of \cref{tab:main}. Speedup over CPU-only autoregressive decoding, averaged over five Spec-Bench benchmarks at $t{=}0$.}
\label{tab:tp_vs_layersplit}
\centering
\small
\setlength{\tabcolsep}{7pt}
\begin{tabular}{@{}l c c c@{}}
\toprule
Model (VRAM budget \gib) & TP & \layersplit & Difference \\
\midrule
Devstral-24B (32)     & 2.34 & 2.84 & $+21\%$ \\
Qwen2.5-32B (48)      & 2.61 & 3.03 & $+16\%$ \\
Llama-3.1-70B (80)    & 1.80 & 2.04 & $+13\%$ \\
Llama-3.1-70B (96)    & 2.52 & 2.93 & $+16\%$ \\
Devstral-2-123B (192) & 3.54 & 3.83 & $+8\%$ \\
\bottomrule
\end{tabular}
\end{table}

\cref{tab:tp_vs_layersplit} shows layer splitting ahead at every configuration, by $8$ to $21\%$. The two strategies differ in how frequently they cross the device boundary: tensor parallelism does so once per layer, layer splitting once per forward pass. At batch size one, each crossing is dominated by fixed kernel-dispatch and synchronization overhead rather than by the transfer or the residual computation it enables, so the per-step cost is governed by the number of layers rather than by the quantity of work performed. At a single token per step, the residual is too small for concurrent execution to offset that overhead. The limitation is one of eager execution rather than of the decomposition.

When used with speculation, however, a tree of candidates passes many tokens through the residual within the same number of boundary crossings, so the fixed cost is amortized over proportionally more work. Co-execution is therefore not realized by tensor parallelism alone, but in combination with the subnetwork draft: the tree provides the residual with sufficient work for concurrency to be beneficial, and the GPU prefix generates that tree at no additional memory cost.

\section{Full Comparison Against SubSpec and SpecExec}
\label{app:main_extended}
\emph{Referenced from \cref{sec:experiments}.}

Per-benchmark throughput speedup ($\times$) and accepted tokens per step ($\tau$) across all targets, shown separately at sampling temperatures $t{=}0$ (\cref{tab:main_extended_t0}) and $t{=}0.6$ (\cref{tab:main_extended_t06}). Column conventions (\emph{On GPU}, \emph{VRAM}, per-benchmark $\times$ / $\tau$, \emph{Mean}) follow the \hyperref[par:baselines]{Baselines} description in \cref{sec:experiments}. Each \specexec block is labelled with the external draft it uses; per-baseline configuration is in \cref{app:baseline_config}.

The two offloading baselines appear only at $t{=}0$ and only for the four targets \cref{tab:main} reports, since they were measured at that table's (model, budget, cores) triples. They do not speculate, so $\tau$ is undefined for them and is shown as ``--''; for the same reason their throughput does not move with temperature, and they are omitted from \cref{tab:main_extended_t06} rather than repeated. Llama-3.1-70B carries two rows per method because \cref{tab:main} evaluates it at two budgets.

\begin{table}[t]
\caption{Per-benchmark results at sampling temperature $t{=}0$ (greedy). VRAM is in \gib.}
\label{tab:main_extended_t0}
\centering
\scriptsize
\setlength{\tabcolsep}{1.7pt}
\begin{tabular}{@{}l l l c r r r r r r r r r r r r@{}}
\toprule
 & & \multicolumn{2}{c}{Used} & \multicolumn{2}{c}{MT-B} & \multicolumn{2}{c}{HE} & \multicolumn{2}{c}{GSM} & \multicolumn{2}{c}{Alp} & \multicolumn{2}{c}{CNN} & \multicolumn{2}{c}{Mean} \\
\cmidrule(lr){3-4} \cmidrule(lr){5-6}\cmidrule(lr){7-8}\cmidrule(lr){9-10}\cmidrule(lr){11-12}\cmidrule(lr){13-14}\cmidrule(lr){15-16}
Target & Method & On GPU & VRAM & $\times$ & $\tau$ & $\times$ & $\tau$ & $\times$ & $\tau$ & $\times$ & $\tau$ & $\times$ & $\tau$ & $\times$ & $\tau$ \\
\midrule
\multirow{7}{*}{\shortstack[l]{L3.1-8B\\\tiny 16\gib\\\tiny 16 cores}}
  & \subspec                    & quantized                 &  7.3 & 3.32 & 28.35 & 4.10 & 31.71 & 3.88 & 31.73 & 3.32 & 25.61 & 3.98 & 31.33 & 3.72 & 29.75 \\
\cmidrule(l){2-16}
  & \multirow{3}{*}{\shortstack[l]{\specexec \\ \tiny L3.2-1B}}  & \texttt{ngl}=4            &  9.1 & 5.75 & 13.66 & 6.70 & 17.98 & 5.75 & 13.86 & 4.70 & 10.85 & 4.70 &  9.68 & 5.52 & 13.20 \\
  &                             & \texttt{ngl}=9            & 11.1 & 5.47 & 13.06 & 6.44 & 17.29 & 5.41 & 12.83 & 4.59 & 10.43 & 4.64 &  9.42 & 5.31 & 12.61 \\
  &                             & \texttt{ngl}=16           & 13.9 & 5.45 & 12.82 & 7.07 & 18.92 & 5.83 & 14.09 & 5.02 & 11.64 & 4.62 &  9.23 & 5.60 & 13.34 \\
\cmidrule(l){2-16}
\rowcolor{gray!10}
\cellcolor{white}  &                             & $55\%$\,($r{=}0.43$)      &  9.4 & 2.91 &  1.51 & 3.83 &  2.66 & 3.36 &  2.17 & 2.94 &  1.47 & 3.53 &  1.94 & 3.31 &  1.95 \\
\rowcolor{gray!10}
\cellcolor{white}  &                             & $70\%$\,($r{=}0.62$)      & 11.5 & 4.00 &  2.07 & 4.51 &  2.83 & 4.32 &  2.61 & 4.07 &  2.14 & 4.64 &  2.48 & 4.31 &  2.43 \\
\rowcolor{gray!10}
\cellcolor{white}  & \multirow{-3}{*}{\stp}      & $85\%$\,($r{=}0.91$)      & 14.5 & 6.74 &  2.81 & 6.83 &  2.98 & 6.82 &  2.93 & 6.86 &  2.77 & 7.88 &  2.86 & 7.03 &  2.87 \\
\midrule
  & \layersplit                 & \texttt{ngl}=27           & 30.6 & 2.85 &    -- & 2.85 &    -- & 2.85 &    -- & 2.80 &    -- & 2.85 &    -- & 2.84 &    -- \\
  & \weightstream               & \texttt{ngl}=25          & 30.7 & 1.29 &    -- & 1.29 &    -- & 1.28 &    -- & 1.28 &    -- & 1.30 &    -- & 1.29 &    -- \\
\cmidrule(l){2-16}
  & \subspec                    & quantized                 & 16.6 & 4.88 & 30.45 & 5.81 & 33.99 & 6.01 & 37.07 & 4.11 & 25.24 & 4.55 & 28.91 & 5.07 & 31.13 \\
\cmidrule(l){2-16}
\rowcolor{gray!10}
\cellcolor{white}  &                             & $45\%$\,($r{=}0.41$)      & 23.2 & 2.59 &  1.11 & 4.09 &  2.66 & 3.57 &  2.14 & 2.54 &  1.14 & 2.76 &  1.26 & 3.11 &  1.66 \\
\rowcolor{gray!10}
\cellcolor{white}  &                             & $60\%$\,($r{=}0.60$)      & 30.2 & 4.22 &  1.81 & 5.28 &  2.87 & 5.09 &  2.69 & 4.03 &  1.85 & 4.33 &  1.90 & 4.59 &  2.22 \\
\rowcolor{gray!10}
\cellcolor{white}\multirow{-6}{*}{\shortstack[l]{Devstral-24B\\\tiny 48\gib\\\tiny 32 cores}}  & \multirow{-3}{*}{\stp}      & $75\%$\,($r{=}0.79$)      & 37.3 & 6.79 &  2.45 & 7.42 &  2.94 & 7.27 &  2.86 & 6.61 &  2.50 & 6.85 &  2.44 & 6.99 &  2.64 \\
\midrule
\multirow{9}{*}{\shortstack[l]{Q2.5-32B\\\tiny 64\gib\\\tiny 32 cores}}
  & \layersplit                 & \texttt{ngl}=45           &  44.0 & 3.06 &    -- & 3.02 &    -- & 3.04 &    -- & 3.03 &    -- & 3.03 &    -- & 3.03 &    -- \\
  & \weightstream               & \texttt{ngl}=43          &  44.0 & 1.46 &    -- & 1.42 &    -- & 1.45 &    -- & 1.43 &    -- & 1.52 &    -- & 1.46 &    -- \\
\cmidrule(l){2-16}
  & \subspec                    & quantized                 &  22.6 & 4.13 & 27.90 & 4.80 & 32.78 & 5.12 & 33.66 & 3.73 & 24.35 & 4.10 & 26.51 & 4.37 & 29.04 \\
\cmidrule(l){2-16}
  & \multirow{3}{*}{\shortstack[l]{\specexec \\ \tiny Q2.5-1.5B}}  & \texttt{ngl}=27           & 35.0 & 4.38 & 12.18 & 6.15 & 18.22 & 6.03 & 17.44 & 3.69 & 10.34 & 3.35 &  9.22 & 4.72 & 13.48 \\
  &                             & \texttt{ngl}=36           & 43.1 & 4.27 & 11.94 & 5.98 & 17.75 & 6.01 & 17.43 & 3.67 & 10.29 & 3.62 & 10.03 & 4.71 & 13.49 \\
  &                             & \texttt{ngl}=45           & 51.3 & 4.16 & 11.49 & 6.20 & 18.37 & 6.03 & 17.51 & 3.85 & 10.81 & 3.39 &  9.39 & 4.73 & 13.51 \\
\cmidrule(l){2-16}
\rowcolor{gray!10}
\cellcolor{white}  &                             & $55\%$\,($r{=}0.47$)      & 34.9 & 3.62 &  1.80 & 4.54 &  2.78 & 4.27 &  2.48 & 3.57 &  1.92 & 4.08 &  2.15 & 4.01 &  2.23 \\
\rowcolor{gray!10}
\cellcolor{white}  &                             & $70\%$\,($r{=}0.64$)      & 43.5 & 4.95 &  2.21 & 5.69 &  2.79 & 5.50 &  2.67 & 4.92 &  2.26 & 5.51 &  2.46 & 5.31 &  2.48 \\
\rowcolor{gray!10}
\cellcolor{white}  & \multirow{-3}{*}{\stp}      & $85\%$\,($r{=}0.82$)      & 52.7 & 7.30 &  2.55 & 7.49 &  2.85 & 7.56 &  2.84 & 7.30 &  2.60 & 7.84 &  2.70 & 7.50 &  2.71 \\
\midrule
\multirow{11}{*}{\shortstack[l]{L3.1-70B\\\tiny 140\gib\\\tiny 64 cores}}
  & \multirow{2}{*}{\layersplit}  & \texttt{ngl}=42         &  71.1 & 2.08 &    -- & 2.04 &    -- & 2.06 &    -- & 2.05 &    -- & 1.99 &    -- & 2.04 &    -- \\
  &                             & \texttt{ngl}=55           &  91.8 & 2.94 &    -- & 2.88 &    -- & 2.94 &    -- & 2.94 &    -- & 2.94 &    -- & 2.93 &    -- \\
\cmidrule(l){2-16}
  & \multirow{2}{*}{\weightstream} & \texttt{ngl}=40       &  71.1 & 0.58 &    -- & 0.58 &    -- & 0.58 &    -- & 0.57 &    -- & 0.58 &    -- & 0.58 &    -- \\
  &                             & \texttt{ngl}=53          &  91.8 & 0.85 &    -- & 0.84 &    -- & 0.84 &    -- & 0.83 &    -- & 0.85 &    -- & 0.84 &    -- \\
\cmidrule(l){2-16}
  & \subspec                    & quantized                 &  44.2 & 4.30 & 33.29 & 4.27 & 29.98 & 4.37 & 32.27 & 3.76 & 28.63 & 4.47 & 34.04 & 4.23 & 31.64 \\
\cmidrule(l){2-16}
  & \multirow{3}{*}{\shortstack[l]{\specexec \\ \tiny L3.1-8B}}  & \texttt{ngl}=22           &  71.0 & 3.74 & 17.13 & 4.65 & 22.95 & 4.25 & 20.02 & 3.27 & 15.30 & 3.24 & 15.10 & 3.83 & 18.10 \\
  &                             & \texttt{ngl}=35           &  91.8 & 3.63 & 16.38 & 4.20 & 20.53 & 4.40 & 20.77 & 3.20 & 15.03 & 3.47 & 16.26 & 3.78 & 17.79 \\
  &                             & \texttt{ngl}=48           & 112.5 & 3.45 & 15.41 & 4.25 & 20.71 & 4.29 & 20.26 & 3.42 & 16.04 & 3.33 & 15.56 & 3.75 & 17.60 \\
\cmidrule(l){2-16}
\rowcolor{gray!10}
\cellcolor{white}  &                             & $50\%$\,($r{=}0.42$)      &  71.2 & 4.28 &  2.36 & 4.56 &  2.75 & 4.59 &  2.67 & 4.02 &  2.28 & 4.53 &  2.60 & 4.40 &  2.53 \\
\rowcolor{gray!10}
\cellcolor{white}  &                             & $65\%$\,($r{=}0.62$)      &  92.3 & 5.74 &  2.72 & 5.77 &  2.92 & 5.85 &  2.88 & 5.47 &  2.66 & 5.81 &  2.82 & 5.73 &  2.80 \\
\rowcolor{gray!10}
\cellcolor{white}  & \multirow{-3}{*}{\stp}      & $80\%$\,($r{=}0.82$)      & 113.4 & 7.92 &  2.88 & 8.01 &  2.97 & 7.89 &  2.93 & 7.61 &  2.86 & 7.78 &  2.90 & 7.84 &  2.91 \\
\midrule
  & \layersplit                 & \texttt{ngl}=69           & 184.3 & 3.86 &    -- & 3.78 &    -- & 3.85 &    -- & 3.83 &    -- & 3.85 &    -- & 3.83 &    -- \\
  & \weightstream               & \texttt{ngl}=67          & 184.4 & 1.12 &    -- & 1.11 &    -- & 1.12 &    -- & 1.11 &    -- & 1.17 &    -- & 1.13 &    -- \\
\cmidrule(l){2-16}
  & \subspec                    & quantized                 &  76.6 & 4.31 & 28.33 & 4.82 & 26.05 & 5.71 & 35.41 & 4.17 & 26.75 & 4.42 & 26.37 & 4.69 & 28.58 \\
\cmidrule(l){2-16}
\rowcolor{gray!10}
\cellcolor{white}  &                             & $60\%$\,($r{=}0.51$)      & 148.8 &  3.88 &  1.59 &  5.76 &  2.75 &  5.19 &  2.38 &  4.31 &  1.62 &  4.51 &  1.74 &  4.73 &  2.02 \\
\rowcolor{gray!10}
\cellcolor{white}  &                             & $75\%$\,($r{=}0.72$)      & 185.2 &  7.20 &  2.43 &  7.81 &  2.94 &  7.79 &  2.84 &  7.10 &  2.47 &  7.20 &  2.45 &  7.42 &  2.63 \\
\rowcolor{gray!10}
\cellcolor{white}\multirow{-6}{*}{\shortstack[l]{Devstral-2-123B\\\tiny 246\gib\\\tiny 64 cores}}  & \multirow{-3}{*}{\stp}      & $90\%$\,($r{=}0.93$)      & 221.5 & 11.18 &  2.89 & 11.07 &  2.98 & 11.27 &  2.97 & 11.19 &  2.91 & 11.18 &  2.87 & 11.18 &  2.92 \\
\bottomrule
\end{tabular}
\end{table}

\begin{table}[t]
\caption{Per-benchmark results at sampling temperature $t{=}0.6$. VRAM is in \gib.}
\label{tab:main_extended_t06}
\centering
\scriptsize
\setlength{\tabcolsep}{1.7pt}
\begin{tabular}{@{}l l l c r r r r r r r r r r r r@{}}
\toprule
 & & \multicolumn{2}{c}{Used} & \multicolumn{2}{c}{MT-B} & \multicolumn{2}{c}{HE} & \multicolumn{2}{c}{GSM} & \multicolumn{2}{c}{Alp} & \multicolumn{2}{c}{CNN} & \multicolumn{2}{c}{Mean} \\
\cmidrule(lr){3-4} \cmidrule(lr){5-6}\cmidrule(lr){7-8}\cmidrule(lr){9-10}\cmidrule(lr){11-12}\cmidrule(lr){13-14}\cmidrule(lr){15-16}
Target & Method & On GPU & VRAM & $\times$ & $\tau$ & $\times$ & $\tau$ & $\times$ & $\tau$ & $\times$ & $\tau$ & $\times$ & $\tau$ & $\times$ & $\tau$ \\
\midrule
\multirow{7}{*}{\shortstack[l]{L3.1-8B\\\tiny 16\gib\\\tiny 16 cores}}
  & \subspec                    & quantized                 &  7.3 & 1.84 & 16.66 & 3.48 & 26.91 & 2.06 & 18.40 & 1.78 & 14.84 & 1.79 & 15.53 & 2.19 & 18.47 \\
\cmidrule(l){2-16}
  & \multirow{3}{*}{\shortstack[l]{\specexec \\ \tiny L3.2-1B}}  & \texttt{ngl}=4            & 10.1 & 4.88 & 11.49 & 6.03 & 16.09 & 5.39 & 12.78 & 3.97 &  9.12 & 4.33 &  8.89 & 4.92 & 11.68 \\
  &                             & \texttt{ngl}=9            & 12.2 & 4.76 & 10.92 & 6.37 & 16.99 & 5.33 & 12.71 & 4.56 & 10.48 & 4.23 &  8.65 & 5.05 & 11.95 \\
  &                             & \texttt{ngl}=16           & 15.0 & 4.84 & 11.28 & 6.33 & 16.96 & 5.41 & 12.78 & 4.38 & 10.06 & 4.48 &  9.01 & 5.09 & 12.02 \\
\cmidrule(l){2-16}
\rowcolor{gray!10}
\cellcolor{white}  &                             & $55\%$\,($r{=}0.43$)      &  9.4 & 2.82 &  1.47 & 3.66 &  2.56 & 3.32 &  2.11 & 2.86 &  1.40 & 3.29 &  1.73 & 3.19 &  1.85 \\
\rowcolor{gray!10}
\cellcolor{white}  &                             & $70\%$\,($r{=}0.62$)      & 11.5 & 4.04 &  2.01 & 4.61 &  2.88 & 4.26 &  2.50 & 4.12 &  2.16 & 4.60 &  2.37 & 4.32 &  2.38 \\
\rowcolor{gray!10}
\cellcolor{white}  & \multirow{-3}{*}{\stp}      & $85\%$\,($r{=}0.91$)      & 14.5 & 6.64 &  2.60 & 6.71 &  2.96 & 7.23 &  2.86 & 7.12 &  2.69 & 7.70 &  2.75 & 7.08 &  2.77 \\
\midrule
  & \subspec                    & quantized                 & 16.6 & 3.12 & 20.43 & 4.86 & 28.25 & 4.61 & 29.55 & 3.02 & 18.63 & 2.49 & 16.78 & 3.62 & 22.73 \\
\cmidrule(l){2-16}
\rowcolor{gray!10}
\cellcolor{white}  &                             & $45\%$\,($r{=}0.41$)      & 23.2 & 2.54 &  1.05 & 3.97 &  2.61 & 3.75 &  2.25 & 2.68 &  1.16 & 2.69 &  1.20 & 3.13 &  1.65 \\
\rowcolor{gray!10}
\cellcolor{white}  &                             & $60\%$\,($r{=}0.60$)      & 30.2 & 4.14 &  1.78 & 5.47 &  2.88 & 5.09 &  2.58 & 4.01 &  1.76 & 4.29 &  1.98 & 4.60 &  2.20 \\
\rowcolor{gray!10}
\cellcolor{white}\multirow{-4}{*}{\shortstack[l]{Devstral-24B\\\tiny 48\gib\\\tiny 32 cores}}  & \multirow{-3}{*}{\stp}      & $75\%$\,($r{=}0.79$)      & 37.4 & 6.77 &  2.37 & 7.25 &  2.91 & 7.18 &  2.85 & 6.44 &  2.36 & 6.97 &  2.54 & 6.92 &  2.61 \\
\midrule
\multirow{7}{*}{\shortstack[l]{Q2.5-32B\\\tiny 64\gib\\\tiny 32 cores}}
  & \subspec                    & quantized                 &  22.6 & 2.17 & 15.09 & 3.46 & 24.23 & 2.76 & 20.11 & 1.92 & 12.94 & 1.78 & 12.77 & 2.42 & 17.03 \\
\cmidrule(l){2-16}
  & \multirow{3}{*}{\shortstack[l]{\specexec \\ \tiny Q2.5-1.5B}}  & \texttt{ngl}=27           & 37.0 & 3.76 & 10.47 & 5.84 & 17.35 & 5.54 & 16.06 & 3.51 &  9.78 & 3.09 &  8.46 & 4.35 & 12.42 \\
  &                             & \texttt{ngl}=36           & 45.2 & 3.83 & 10.69 & 6.06 & 17.95 & 5.75 & 16.66 & 3.48 &  9.70 & 3.16 &  8.65 & 4.46 & 12.73 \\
  &                             & \texttt{ngl}=45           & 53.4 & 3.81 & 10.62 & 5.93 & 17.64 & 5.48 & 15.90 & 3.79 & 10.66 & 3.25 &  8.92 & 4.45 & 12.75 \\
\cmidrule(l){2-16}
\rowcolor{gray!10}
\cellcolor{white}  &                             & $55\%$\,($r{=}0.47$)      & 34.9 & 3.43 &  1.71 & 4.44 &  2.72 & 4.21 &  2.45 & 3.42 &  1.80 & 3.86 &  2.01 & 3.87 &  2.14 \\
\rowcolor{gray!10}
\cellcolor{white}  &                             & $70\%$\,($r{=}0.64$)      & 43.5 & 4.77 &  2.10 & 5.70 &  2.78 & 5.40 &  2.60 & 4.97 &  2.18 & 5.31 &  2.31 & 5.23 &  2.39 \\
\rowcolor{gray!10}
\cellcolor{white}  & \multirow{-3}{*}{\stp}      & $85\%$\,($r{=}0.82$)      & 52.7 & 7.05 &  2.44 & 7.52 &  2.83 & 7.60 &  2.80 & 6.81 &  2.39 & 7.53 &  2.49 & 7.30 &  2.59 \\
\midrule
\multirow{7}{*}{\shortstack[l]{L3.1-70B\\\tiny 140\gib\\\tiny 64 cores}}
  & \subspec                    & quantized                 &  44.2 & 2.63 & 21.34 & 3.58 & 25.97 & 2.17 & 17.76 & 2.62 & 20.46 & 2.34 & 19.31 & 2.67 & 20.97 \\
\cmidrule(l){2-16}
  & \multirow{3}{*}{\shortstack[l]{\specexec \\ \tiny L3.1-8B}}  & \texttt{ngl}=22           &  72.4 & 3.10 & 14.16 & 4.03 & 19.87 & 3.95 & 18.69 & 3.10 & 14.38 & 2.96 & 13.73 & 3.43 & 16.17 \\
  &                             & \texttt{ngl}=35           &  93.1 & 3.27 & 14.86 & 4.14 & 20.15 & 3.68 & 17.33 & 2.82 & 13.00 & 2.96 & 13.75 & 3.37 & 15.82 \\
  &                             & \texttt{ngl}=48           & 113.8 & 3.32 & 15.09 & 4.06 & 19.97 & 3.52 & 16.48 & 2.94 & 13.76 & 3.03 & 14.17 & 3.37 & 15.89 \\
\cmidrule(l){2-16}
\rowcolor{gray!10}
\cellcolor{white}  &                             & $50\%$\,($r{=}0.42$)      &  71.2 & 4.06 &  2.25 & 4.53 &  2.70 & 4.44 &  2.60 & 3.98 &  2.28 & 4.48 &  2.51 & 4.30 &  2.47 \\
\rowcolor{gray!10}
\cellcolor{white}  &                             & $65\%$\,($r{=}0.62$)      &  92.3 & 5.54 &  2.60 & 5.82 &  2.90 & 5.71 &  2.77 & 5.49 &  2.69 & 5.45 &  2.72 & 5.60 &  2.74 \\
\rowcolor{gray!10}
\cellcolor{white}  & \multirow{-3}{*}{\stp}      & $80\%$\,($r{=}0.82$)      & 113.4 & 7.62 &  2.72 & 7.80 &  2.95 & 7.77 &  2.82 & 7.83 &  2.77 & 7.62 &  2.80 & 7.73 &  2.81 \\
\midrule
  & \subspec                    & quantized                 &  76.6 & 3.62 & 23.51 & 4.63 & 24.71 & 5.06 & 31.67 & 4.23 & 26.09 & 3.06 & 19.93 & 4.12 & 25.18 \\
\cmidrule(l){2-16}
\rowcolor{gray!10}
\cellcolor{white}  &                             & $60\%$\,($r{=}0.51$)      & 148.8 &  4.20 &  1.59 &  5.73 &  2.74 &  5.20 &  2.26 &  4.33 &  1.63 &  4.55 &  1.75 &  4.80 &  1.99 \\
\rowcolor{gray!10}
\cellcolor{white}  &                             & $75\%$\,($r{=}0.72$)      & 185.2 &  7.07 &  2.43 &  7.85 &  2.93 &  7.74 &  2.80 &  7.02 &  2.40 &  7.38 &  2.51 &  7.41 &  2.61 \\
\rowcolor{gray!10}
\cellcolor{white}\multirow{-4}{*}{\shortstack[l]{Devstral-2-123B\\\tiny 246\gib\\\tiny 64 cores}}  & \multirow{-3}{*}{\stp}      & $90\%$\,($r{=}0.93$)      & 221.6 & 11.06 &  2.84 & 11.05 &  2.96 & 11.25 &  2.92 & 10.73 &  2.83 & 10.94 &  2.84 & 11.00 &  2.88 \\
\bottomrule
\end{tabular}
\end{table}

\section{Comparison of Different Pruners}
\label{app:pruner_comparison}
\emph{Referenced from \cref{sec:prelim} and \cref{sec:dynamic_rank}.}

In this section, we identify four structured pruning methods that produce importance orderings suitable for channel-wise FFN decomposition. Each arrives at the ordering through a different mechanism, but all share the key property that selecting the top-$k$ channels yields a valid sub-model while the remaining channels form a complementary shard.

\paragraph{\modhifi.} \modhifi~\citep{kashyap2025modhifi} defines a Component Similarity Matrix (CSM) that captures each channel's contribution to the layer output. For a SwiGLU layer with down-projection $\wdown \in \mathbb{R}^{d \times \dff}$ and intermediate activations $\Phi(X) = \silu(X W_{\text{up}}) \odot (X W_{\text{gate}}) \in \mathbb{R}^{T \times \dff}$, the aggregated CSM is:
\begin{equation}
Q_{\text{agg}} = \big(\wdown^\top \wdown\big) \odot \mathbb{E}\big[\Phi(X)^\top \Phi(X)\big]
\label{eq:modhifi_csm}
\end{equation}
where $\odot$ denotes the Hadamard product. Singleton Fidelity scores are then obtained via Cholesky decomposition $Q_{\text{agg}} = L L^\top$, with $\text{score}[i] = \|L[i,:]\|^2$. Channels are sorted by descending score and the FFN weight matrices are reordered accordingly, so that the first $k$ channels correspond to the most salient intermediate dimensions.

\paragraph{\wandasr.} \wandasr~\citep{sun2024wanda} scores each intermediate channel $i$ by the product of its mean activation magnitude and the corresponding column norm of the down-projection:
\begin{equation}
\text{score}[i] = \frac{1}{T}\sum_{t=1}^{T} |\Phi_{t,i}| \;\cdot\; \|\wdown[:,i]\|_2
\label{eq:wanda_score}
\end{equation}
where $\Phi \in \mathbb{R}^{T \times \dff}$ is the intermediate activation (input to $\wdown$). This is a diagonal approximation: it captures per-channel importance without modeling cross-channel correlations, making it computationally inexpensive. Channels are sorted by descending score and the weight matrices reordered to produce the same contiguous-prefix property as \modhifi.

\paragraph{\slicegpt.} \slicegpt~\citep{ashkboos2024slicegpt} operates in a fundamentally different manner. Rather than reordering existing channels, it applies learned orthogonal rotations that transform the weight matrices into a basis where information is concentrated in leading dimensions. For each layer transition (embedding to attention, attention to MLP, MLP to next layer), a PCA-derived rotation matrix $Q$ is computed from the activation covariance:
\begin{equation}
H = \mathbb{E}[X^\top X]
\label{eq:slicegpt_pca}
\end{equation}
Let $Q$ be the eigenvectors of $H$ arranged in descending order of their corresponding eigenvalues. Weight matrices are rotated accordingly ($W' = Q^\top W Q$ for intermediate layers), and shortcut matrices $Q_{\text{skip}} = Q_{\text{in}}^\top Q_{\text{out}}$ are installed at residual connections to maintain the correct basis across skip paths. After rotation, removing trailing dimensions by truncation is equivalent to removing the least informative components. The rotation is \emph{not} a simple reordering: it produces a new basis, meaning the rotated model at ratio 1.0 is mathematically equivalent to the original but at any ratio below 1.0 introduces an approximation error that depends on how well the PCA concentrates variance.

\begin{figure}[t]
\centering
\includegraphics[width=\linewidth]{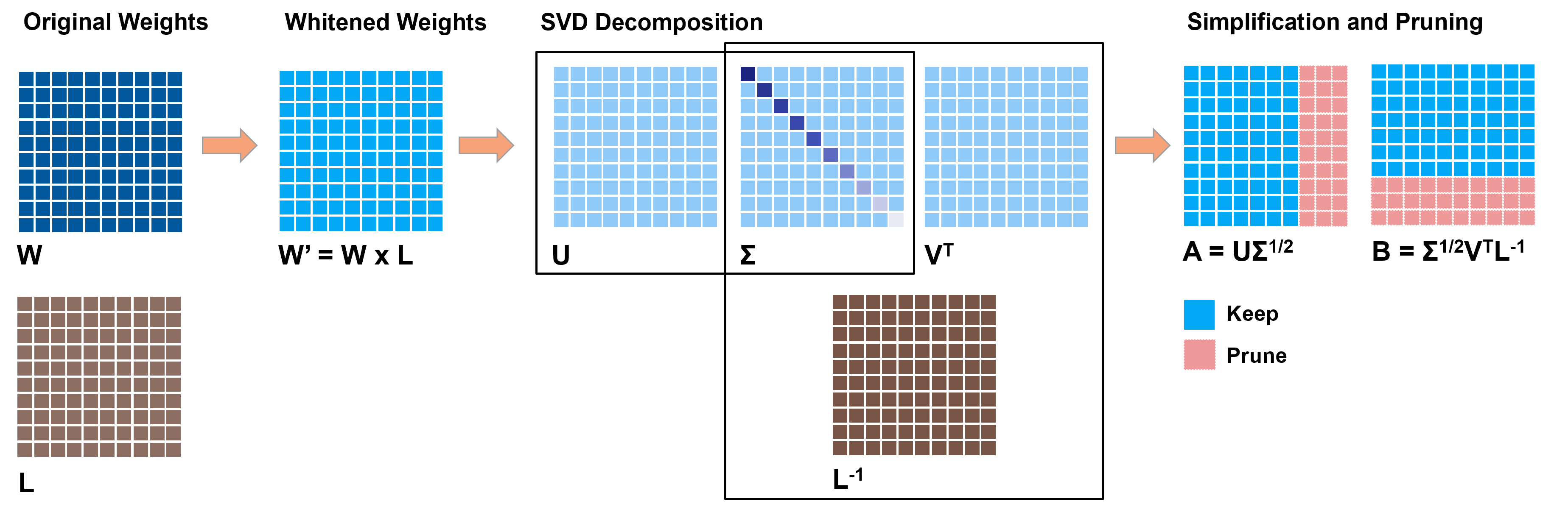}
\caption{Overview of the \svdllm decomposition pipeline. Starting from original weights $W$, the whitening transformation using Cholesky factor $L$ (derived from input covariances) produces $W' = WL$. SVD on $W'$ yields components ordered by importance. $L^{-1}$ is incorporated into the decomposed matrices to produce full-rank factors $A$ and $B$ such that $AB = W$. Truncation to rank $k$ is then applied dynamically at runtime.}
\label{fig:svd_flow}
\end{figure}

\paragraph{\svdllm.} \svdllm~\citep{wang2024svdllm} uses activation-aware whitening followed by SVD to produce a low-rank factorization of each weight matrix. Starting from the original weight $W \in \mathbb{R}^{m \times n}$, the method first computes the Cholesky factor $L$ of the input covariance $\mathbb{E}[X^\top X] = L L^\top$, then performs SVD on the whitened weights:
\begin{equation}
W' = W L = U \Sigma V^\top
\label{eq:svdllm_decompose}
\end{equation}
The singular values in $\Sigma$ are ordered by magnitude, providing a natural importance ranking. The whitening is then inverted by incorporating $L^{-1}$ into the full second factor \emph{before} any truncation:
\begin{equation}
A = U \cdot \Sigma^{1/2}, \qquad B = \Sigma^{1/2} \cdot V^\top \cdot L^{-1}
\label{eq:svdllm_factors}
\end{equation}
so that $A B = W$ exactly (at full rank). The factored representation $W = AB$ replaces the original weight matrix, and truncation to rank $k$ is applied dynamically at runtime by retaining only the first $k$ columns of $A$ and first $k$ rows of $B$. The rank $k$ is determined by the active ratio $r$ via $k = \lfloor r \cdot m \cdot n / (m + n) \rfloor$. \cref{fig:svd_flow} illustrates the full pipeline.

An important caveat: unlike \modhifi, \wandasr, and \slicegpt, which produce exact reorderings or rotations (the model at ratio 1.0 is identical to the original), \svdllm at ratio 1.0 is not lossless. The rank formula $k = \lfloor r \cdot m \cdot n / (m + n) \rfloor$ is chosen to keep the total parameter count of $A$ and $B$ equal to that of the original $W$, which means even at $r{=}1.0$ the rank $k$ is strictly less than $\min(m, n)$, introducing truncation. In our experiments on Llama-3.1-8B-Instruct, \svdllm at ratio 1.0 achieves 55.75\% MMLU accuracy compared to the original model's 63\% (\cref{tab:8b_ppl_mmlu}), confirming that this inherent rank reduction incurs a quality cost before any further compression is applied.

\paragraph{Empirical comparison.} We evaluate all four pruners on two models: Llama-3.1-8B-Instruct (wikitext calibration) and Devstral-Small-2-24B-Instruct-2512 (starcoderdata calibration). All experiments use MLP-only pruning (attention layers are unmodified). We report model quality metrics (perplexity, MMLU, HumanEval) and speculative decoding acceptance rates at tree depth 0/1/2 using Spec-Bench prompts with tree config $\text{depth}{=}3, \text{width}{=}3, \text{mode}{=}\text{narrow}$. Quality is reported in \cref{tab:8b_ppl_mmlu,tab:24b_humaneval}, and acceptance in \cref{tab:8b_accept,tab:24b_accept}.

\begin{table}[t]
\caption{Llama-3.1-8B-Instruct: Wikitext-2 perplexity ($\downarrow$) and MMLU accuracy (\%, $\uparrow$) as a function of MLP-only ratio $r$. Lower PPL and higher MMLU indicate better model quality. \modhifi achieves the best PPL at every ratio; \svdllm incurs quality loss even at $r{=}1.0$ due to its rank-constrained factorization.}
\label{tab:8b_ppl_mmlu}
\centering
\small
\setlength{\tabcolsep}{4pt}
\begin{tabular}{@{}c rr rr rr rr@{}}
\toprule
& \multicolumn{2}{c}{\modhifi} & \multicolumn{2}{c}{\wandasr} & \multicolumn{2}{c}{\slicegpt} & \multicolumn{2}{c}{\svdllm} \\
\cmidrule(lr){2-3} \cmidrule(lr){4-5} \cmidrule(lr){6-7} \cmidrule(lr){8-9}
Ratio $r$ & PPL & MMLU & PPL & MMLU & PPL & MMLU & PPL & MMLU \\
\midrule
1.00 &  7.2 & 63.1 &  7.2 & 63.1 &  7.2 & 63.2 &  8.8 & 55.7 \\
0.90 &  7.9 & 59.9 &  8.1 & 56.6 & 12.8 & 27.2 & 10.1 & 51.2 \\
0.80 &  9.0 & 47.8 &  9.6 & 50.4 & 17.5 & 30.5 & 12.5 & 38.4 \\
0.70 & 10.5 & 40.8 & 12.4 & 43.0 & 27.7 & 23.9 & 17.4 & 32.0 \\
0.60 & 13.2 & 28.8 & 17.7 & 36.1 & 58.3 & 23.1 & 28.7 & 24.7 \\
\bottomrule
\end{tabular}
\end{table}

\begin{table}[t]
\caption{Llama-3.1-8B-Instruct: acceptance rates (\%) at tree depth 0/1/2 on Spec-Bench summarization prompts (80 samples) as a function of MLP-only ratio $r$. Higher values indicate closer alignment between the draft prefix and the full model. \modhifi and \wandasr maintain high acceptance at all ratios; \slicegpt degrades rapidly below $r{=}0.75$.}
\label{tab:8b_accept}
\centering
\small
\setlength{\tabcolsep}{4pt}
\begin{tabular}{@{}c ccc ccc ccc ccc@{}}
\toprule
& \multicolumn{3}{c}{\modhifi} & \multicolumn{3}{c}{\wandasr} & \multicolumn{3}{c}{\slicegpt} & \multicolumn{3}{c}{\svdllm} \\
\cmidrule(lr){2-4} \cmidrule(lr){5-7} \cmidrule(lr){8-10} \cmidrule(lr){11-13}
Ratio $r$ & D0 & D1 & D2 & D0 & D1 & D2 & D0 & D1 & D2 & D0 & D1 & D2 \\
\midrule
0.90 & 100 & 99 & 92 & 100 & 98 & 91 & 93 & 85 & 66 & 100 & 99 & 93 \\
0.75 &  99 & 96 & 85 &  98 & 95 & 82 & 89 & 79 & 59 &  98 & 95 & 83 \\
0.60 &  97 & 92 & 78 &  96 & 89 & 73 & 85 & 68 & 47 &  95 & 88 & 70 \\
0.45 &  95 & 86 & 67 &  92 & 80 & 61 & 73 & 49 & 28 &  86 & 71 & 49 \\
\bottomrule
\end{tabular}
\end{table}

\begin{table}[t]
\caption{Devstral-24B: acceptance rates (\%) at tree depth 0/1/2 on Spec-Bench coding prompts (ten samples) as a function of MLP-only ratio $r$. The same pattern holds as for the 8B model: \modhifi and \wandasr maintain high acceptance, while \slicegpt and \svdllm degrade sharply at lower ratios.}
\label{tab:24b_accept}
\centering
\small
\setlength{\tabcolsep}{4pt}
\begin{tabular}{@{}c ccc ccc ccc ccc@{}}
\toprule
& \multicolumn{3}{c}{\modhifi} & \multicolumn{3}{c}{\wandasr} & \multicolumn{3}{c}{\slicegpt} & \multicolumn{3}{c}{\svdllm} \\
\cmidrule(lr){2-4} \cmidrule(lr){5-7} \cmidrule(lr){8-10} \cmidrule(lr){11-13}
Ratio $r$ & D0 & D1 & D2 & D0 & D1 & D2 & D0 & D1 & D2 & D0 & D1 & D2 \\
\midrule
0.90 & 100 & 98 & 94 & 100 & 98 & 94 & 98 & 95 & 88 &  99 & 98 & 92 \\
0.75 &  98 & 95 & 85 &  97 & 95 & 88 & 94 & 88 & 73 &  94 & 86 & 73 \\
0.60 &  96 & 90 & 81 &  95 & 88 & 76 & 83 & 69 & 47 &  80 & 60 & 38 \\
0.45 &  85 & 72 & 54 &  88 & 74 & 55 & 57 & 32 & 21 &  56 & 32 & 18 \\
\bottomrule
\end{tabular}
\end{table}

\begin{table}[t]
\caption{Devstral-24B: HumanEval pass@1 accuracy (\%) as a function of MLP-only ratio $r$. \modhifi retains the highest coding accuracy at every ratio below 0.9. \slicegpt and \svdllm collapse below $r{=}0.70$, producing near-zero pass rates at $r{=}0.60$.}
\label{tab:24b_humaneval}
\centering
\small
\setlength{\tabcolsep}{5pt}
\begin{tabular}{@{}c r r r r@{}}
\toprule
Ratio $r$ & \modhifi & \wandasr & \slicegpt & \svdllm \\
\midrule
1.00 & 85.98 & 87.80 & 85.98 & 84.15 \\
0.90 & 82.32 & 86.59 & 81.71 & 79.27 \\
0.80 & 80.49 & 73.17 & 59.15 & 56.71 \\
0.70 & 60.37 & 53.05 & 22.56 & 29.27 \\
0.60 & 41.46 & 36.59 &  0.61 &  4.27 \\
\bottomrule
\end{tabular}
\end{table}

\section{Analysis of Performance in Different Settings}
\label{app:performance_analysis}

This section characterizes \stp's performance across three deployment knobs: the draft ratio $r$ (\cref{app:acceptance_ratios}), the number of CPU cores allocated to residual compute (\cref{app:cpu_cores}), and the tree configuration used for draft generation (\cref{app:tree_config}). It also reports per-depth acceptance rates across the ten model scales of \cref{tab:sweep} (\cref{app:sweep_acceptance}).

\subsection{Across draft ratios}
\label{app:acceptance_ratios}
\emph{Referenced from \cref{sec:conclusion}.}

In the main results (\cref{tab:main}), each model is evaluated at a single ratio $r$ chosen to fit a given GPU memory budget. A natural question is how \stp performance varies as $r$ decreases, i.e., as more FFN computation is offloaded to the CPU and the draft prefix becomes a smaller fraction of the full model. Understanding this relationship is important for two reasons: it reveals the operating region where \stp provides a net benefit over simpler alternatives, and it characterizes the point at which the draft prefix diverges too far from the full model's output distribution for speculative decoding to compensate for the verification overhead.

We use Devstral-2-123B (246\gib in BF16) on the server platform (\epyc{} CPU, \instinct{} GPU with 288\gib VRAM) and sweep $r$ from 0.90 to 0.10 in steps of 0.10. At each ratio, we run three methods: tensor parallelism alone (TP), heterogeneous speculative decoding (Het.Spec), and full \stp, using 64 CPU cores, Spec-Bench coding prompts (ten samples, 128 output tokens, three runs per configuration), and tree config $\text{depth}{=}3, \text{width}{=}3, \text{mode}{=}\text{narrow}$. All models are prepared with \modhifi using the same calibration configuration as in \cref{sec:experiments}. Results are reported in \cref{tab:ratio_sweep}.

\begin{table}[t]
\caption{Devstral-2-123B performance across draft ratios on the server platform (\epyc{}, \instinct{} 288\gib). TP, Het.Spec, and \stp columns report speedup ($\times$) over CPU-only autoregressive baseline. VRAM is in \gib. Acceptance reports depth 0/1/2 rates (\%). }
\label{tab:ratio_sweep}
\centering
\small
\begin{tabular}{@{}c r r r c c@{}}
\toprule
& \multicolumn{3}{c}{Speedup ($\times$)} & \stp & \\
\cmidrule(lr){2-4}
Ratio $r$ & TP & Het.Spec & \textbf{\stp} & VRAM & Accept.\,\% \\
\midrule
0.90 & 7.86 & 3.09 & \textbf{10.71} & 216.1 & 100/99/93 \\
0.80 & 4.73 & 3.07 & \textbf{8.69} & 198.9 & 100/97/89 \\
0.70 & 3.31 & 2.96 & \textbf{7.16} & 181.5 & 98/93/79 \\
0.60 & 2.76 & 2.81 & \textbf{6.22} & 164.3 & 91/84/69 \\
0.50 & 2.24 & 2.59 & \textbf{5.28} & 146.8 & 85/73/58 \\
0.40 & 1.95 & 2.22 & \textbf{4.01} & 129.5 & 72/54/38 \\
0.30 & 1.71 & 1.47 & \textbf{2.43} & 112.2 & 39/19/10 \\
0.20 & 1.51 & 0.96 & 1.48 & 94.7 & 7/1/0 \\
0.10 & 1.40 & 0.90 & 1.27 & 77.6 & 2/0/0 \\
\bottomrule
\end{tabular}
\end{table}

\paragraph{Observations.} Three regions emerge. At high ratios ($r \geq 0.60$), \stp dominates both alternatives by a wide margin, achieving 6.22--10.71$\times$ speedup while TP reaches 2.76--7.86$\times$ and Het.Spec 2.81--3.09$\times$. Acceptance rates remain strong (depth-0 $\geq$ 91\%), confirming that the saliency ordering preserves draft quality even when 40\% of FFN channels are offloaded. At moderate ratios ($0.30 \leq r \leq 0.50$), \stp still outperforms both alternatives but the gap narrows as acceptance rates degrade: depth-0 falls from 85\% to 39\%, and the speculative benefit shrinks accordingly. Het.Spec also declines in this range as its draft quality suffers from the same reduced prefix. At low ratios ($r \leq 0.20$), acceptance rates collapse (depth-0 drops to 7\% at $r{=}0.20$ and 2\% at $r{=}0.10$), and \stp falls below TP. This is the crossover point: with near-zero acceptance, the overhead of tree construction and verification exceeds the benefit of speculative token generation, and simple tensor parallelism without speculation becomes preferable. Het.Spec falls below 1.0$\times$ for $r \leq 0.20$, indicating that speculation actively harms throughput at these ratios. The practical implication is that \stp is beneficial for $r \geq 0.30$, which covers the vast majority of deployment scenarios in \cref{tab:main}.

\subsection{Across CPU core counts}
\label{app:cpu_cores}
\emph{Referenced from \cref{sec:experiments}.}

\begin{figure}[t]
\centering
\includegraphics[width=0.60\linewidth]{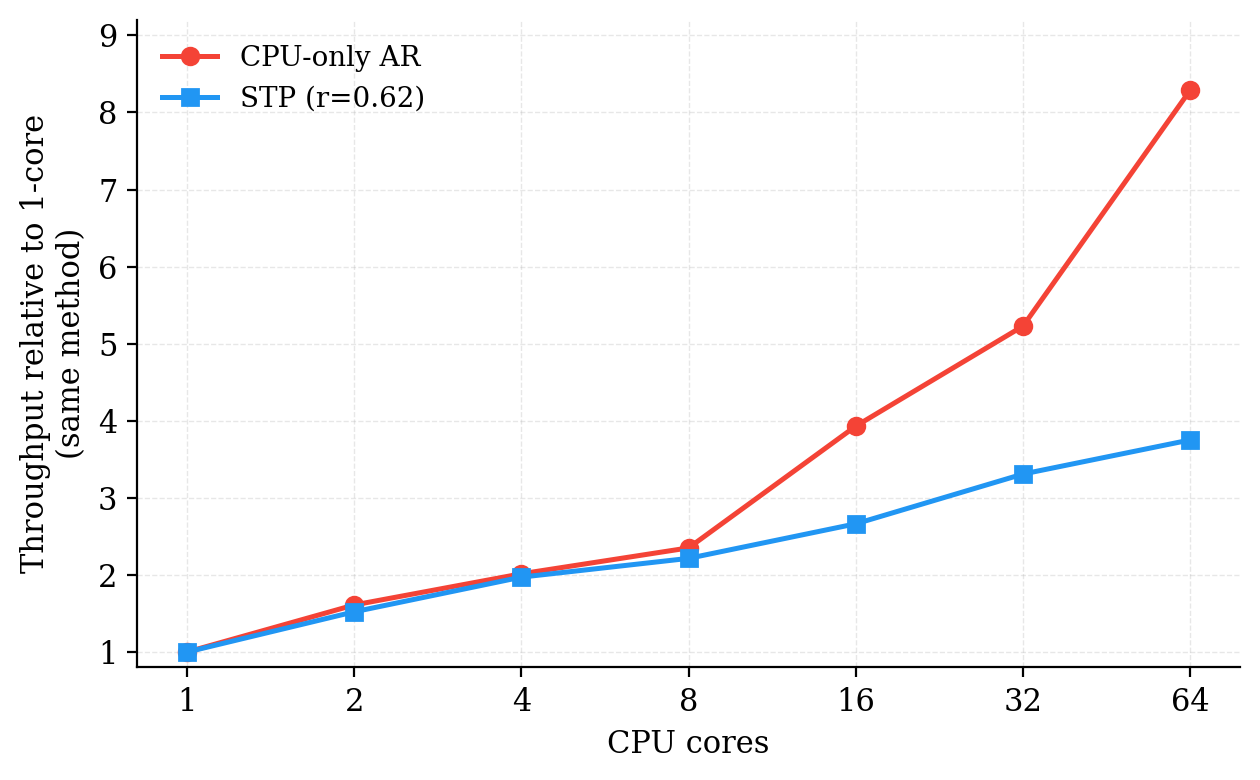}
\caption{Throughput scaling with CPU core count on Llama-3.1-8B-Instruct, Spec-Bench coding, $r{=}0.62$, normalized to each method's $1$-core throughput. CPU-only autoregressive decoding is compute-bound and scales roughly with the allocated cores ($8.3\times$ at $64$ cores). \stp's residual FFN is only a fraction of a full forward pass, so its scaling saturates earlier: $2\times$ at $8$ cores and $3.75\times$ at $64$ cores, with the final doublings from $16 \to 32 \to 64$ cores yielding only ${\sim}40\%$ cumulative gain.}
\label{fig:cpu_core_scaling}
\end{figure}

\stp depends on CPU compute to execute the residual FFN channels while the GPU handles attention and the top-$k$ prefix. We investigate how \stp's throughput scales with the number of CPU cores allocated to this residual, and at what point additional cores stop helping. To answer this, we fix the target to Llama-3.1-8B-Instruct at $r{=}0.62$ and sweep the CPU allocation from $1$ to $64$ cores in powers of two, measuring both \stp and a CPU-only autoregressive baseline on ten Spec-Bench coding examples at each core count. \cref{fig:cpu_core_scaling} reports throughput at each core count, normalized to the same method's throughput at a single core; this isolates the scaling behavior of each method from their absolute performance.

Two regimes emerge. Up to $8$ cores the two methods scale at nearly the same rate, reaching $2.35\times$ and $2.22\times$ of their respective single-core throughput: the CPU residual in \stp is still compute-bound, so each added core shortens the verify phase and with it the step. Above $8$ cores, the two curves separate sharply. CPU-only AR continues to scale well (it is a full forward pass on every token and has ample parallelism to exploit), while \stp's scaling flattens because the residual has shrunk enough that the per-step latency is dominated by other terms: the GPU prefix computation, the per-layer CPU$\leftrightarrow$GPU synchronization, and the tree-structured draft step. At $64$ cores, \stp is still $2.83\times$ faster than CPU-only AR in absolute terms, but the marginal value of each extra core is small: after $16$ cores, doubling the allocation yields under $25\%$ additional throughput. We therefore pair larger targets with larger core allocations only up to the point where the residual compute matches the concurrent GPU prefix time; beyond that, the allocation can be redirected to concurrent requests or left available for other workloads.

\subsection{Across tree configurations}
\label{app:tree_config}
\emph{Referenced from \cref{app:baseline_config}.}

\stp's draft phase expands a tree of candidate tokens parameterized by depth $D$ (number of expansion rounds), width $W$ (maximum branching factor at each round), and mode $M$: \textit{narrow} progressively reduces the branching factor at deeper rounds, while \textit{full} keeps it constant. To characterize this design space, we sweep $D \in \{1, 3, 5\}$ and $W \in \{1, 3, 5\}$ under both modes, holding the target fixed at Llama-3.1-8B-Instruct, $r{=}0.62$, using 16 CPU cores, on ten Spec-Bench coding examples. \cref{tab:tree_config_sweep} reports, for each configuration, the total number of tree candidates, throughput relative to the smallest tree ($D{=}1, W{=}1$, one candidate per step), and average accepted tokens per step $\tau$ (shown as accepted\,/\,depth).

\begin{table}[t]
\caption{Tree configuration sweep on Llama-3.1-8B at $r{=}0.62$, 16 CPU cores, on ten Spec-Bench coding examples. Throughput is reported relative to the smallest tree ($D{=}1, W{=}1$, one candidate per step); $\tau$ is average accepted tokens per step, shown as accepted\,/\,depth. Bold marks the best speedup in the sweep.}
\label{tab:tree_config_sweep}
\centering
\small
\setlength{\tabcolsep}{5pt}
\begin{tabular}{@{}c c r r r r r r@{}}
\toprule
& & \multicolumn{3}{c}{\textit{mode = narrow}} & \multicolumn{3}{c}{\textit{mode = full}} \\
\cmidrule(lr){3-5} \cmidrule(lr){6-8}
$D$ & $W$ & Candidates & $\times$ & $\tau$ & Candidates & $\times$ & $\tau$ \\
\midrule
1 & 1 &   1 & 1.00 & 0.87 / 1 &    1 & 1.00 & 0.87 / 1 \\
1 & 3 &   3 & 1.03 & 0.98 / 1 &    3 & 1.05 & 0.98 / 1 \\
1 & 5 &   5 & 1.05 & 0.99 / 1 &    5 & 1.04 & 0.99 / 1 \\
\cmidrule(lr){1-8}
3 & 1 &   3 & 1.41 & 2.22 / 3 &    3 & 1.30 & 2.22 / 3 \\
3 & 3 &  15 & 1.52 & 2.59 / 3 &   39 & 1.39 & 2.77 / 3 \\
3 & 5 &  85 & 0.96 & 2.80 / 3 &  155 & 0.79 & 2.86 / 3 \\
\cmidrule(lr){1-8}
5 & 1 &   5 & 1.61 & 3.34 / 5 &    5 & 1.60 & 3.34 / 5 \\
5 & 3 &  \textbf{27} & \textbf{1.68} & \textbf{4.01 / 5} &  363 & 0.61 & 4.61 / 5 \\
5 & 5 & 325 & 0.63 & 4.65 / 5 & 3905 & 0.09 & 4.84 / 5 \\
\bottomrule
\end{tabular}
\end{table}

Three trends emerge. First, depth helps substantially: stepping from $D{=}1$ to $D{=}3$ at $W{=}3, \text{narrow}$ raises throughput from $1.03\times$ to $1.52\times$, because the verifier gets to accept more than one token per step. Extending to $D{=}5, \text{narrow}$ yields a further $10\%$ ($1.52\times \to 1.68\times$), but only when $W$ stays small. Second, width helps up to a narrow sweet spot and then hurts sharply: at $D{=}3$, increasing width from $W{=}1$ to $W{=}3$ raises speedup $1.41\times \to 1.52\times$, but $W{=}5$ collapses it to $0.96\times$ because the verifier must process 85 candidates per step instead of 15. Third, \textit{full} is consistently slower than \textit{narrow} at $D \geq 3$: it retains the full branching factor at every depth, inflating candidate count (39 vs 15 at $D{=}3, W{=}3$; 363 vs 27 at $D{=}5, W{=}3$) and therefore verify cost, without a proportional gain in acceptance. The worst configuration, $D{=}5, W{=}5, \text{full}$, produces 3905 candidates and collapses throughput to $0.09\times$.

On the 8B target in this sweep, the best configuration is $D{=}5, W{=}3, \text{narrow}$ at $1.68\times$. However, we select $D{=}3, W{=}3, \text{narrow}$ for the server-class targets in \cref{tab:main} and the server rows of \cref{tab:sweep}: on the larger models, we found $D{=}3, W{=}3, \text{narrow}$ to consistently outperform $D{=}5, W{=}3, \text{narrow}$, as per-step verify cost grows with model size and the deeper tree amplifies that penalty without a corresponding gain in accepted tokens. The desktop rows of \cref{tab:sweep} use a separate default ($D{=}4, W{=}2, \text{full}$) tuned to the weaker CPU and smaller GPU of that tier.

\subsection{Per-depth acceptance across model scales}
\label{app:sweep_acceptance}
\emph{Referenced from \cref{sec:experiments}.}

\cref{tab:sweep_acceptance} reports per-depth acceptance rates for all ten models from \cref{tab:sweep}. Depth-0 acceptance (the first draft token) is at least 82\% for models with $r \geq 0.60$ and approaches saturation at high ratios (99\% on Llama-3.1-70B at $r{=}0.85$, 96\% on Qwen2.5-Coder-14B at $r{=}0.70$). This reflects \modhifi's saliency ordering: the top-$k$ channels drive token selection, while the excluded channels contribute minimally to the output distribution. Acceptance degrades gradually as $r$ decreases rather than collapsing, giving \stp a wide operating regime for trading draft width against residual CPU compute.

\begin{table}[t]
\caption{\stp acceptance rates (\%) at each tree depth for all models and ratios in \cref{tab:sweep}. Depth\,0 is the first draft token, depth\,1 the second, depth\,2 the third, and depth\,3 the fourth. Desktop runs use tree $\text{depth}{=}4$ (four accepted-depth columns); server runs use tree $\text{depth}{=}3$ (three accepted-depth columns), so Depth\,3 is reported as -- for server rows. Higher values indicate closer alignment between the draft prefix and the full model's output distribution.}
\label{tab:sweep_acceptance}
\centering
\small
\setlength{\tabcolsep}{5pt}
\begin{tabular}{@{}l c r r r r@{}}
\toprule
& & \multicolumn{4}{c}{\stp Acceptance (\%)} \\
\cmidrule(lr){3-6}
Model & Ratio $r$ & Depth\,0 & Depth\,1 & Depth\,2 & Depth\,3 \\
\midrule
\multicolumn{6}{l}{\textit{Desktop}} \\
\midrule
Llama-3.2-1B      & 0.35 &  66 &  40 & 31 & 26 \\
Qwen3-VL-2B       & 0.50 &  71 &  57 & 46 & 38 \\
Llama-3.2-3B      & 0.60 &  93 &  87 & 83 & 81 \\
Qwen3-VL-4B       & 0.65 &  82 &  65 & 58 & 51 \\
Qwen3-VL-8B       & 0.75 &  87 &  76 & 69 & 63 \\
Qwen2.5-Coder-14B & 0.70 &  96 &  93 & 91 & 89 \\
Devstral-24B       & 0.60 &  90 &  82 & 71 & 63 \\
\midrule
\multicolumn{6}{l}{\textit{Server}} \\
\midrule
Gemma-4-31B        & 0.55 &  90 &  83 & 70 & -- \\
Llama-3.1-70B      & 0.85 &  99 &  98 & 93 & -- \\
Devstral-2-123B    & 0.70 &  98 &  93 & 79 & -- \\
\bottomrule
\end{tabular}
\end{table}

\section{Why Existing SD Methods Fail on CPUs}
\label{app:cpu_sd_fail}
\emph{Referenced from \cref{sec:prelim}.}

Speculative decoding methods achieve significant speedups on GPUs by amortizing the cost of draft generation and verification across parallel hardware. A natural question is whether these gains transfer to CPUs, which is the relevant setting when a model exceeds GPU memory. We show that they do not: every method we evaluated either breaks even or degrades throughput on CPUs, despite achieving 1.66--3.68$\times$ speedup on GPUs with the same models.

\paragraph{Scope of the comparison.} The methods measured here are \emph{homogeneous}: draft and verifier occupy the same device, and the design presumes the full verifier fits in its memory. The same holds for more recent entrants such as DFlash~\citep{chen2026dflash}. None provides a mechanism for spanning a CPU--GPU boundary, so where the model exceeds VRAM they cannot be deployed as published; we therefore run them entirely on the CPU.

\subsection{CPU vs.\ GPU Scaling with Multi-Token Forward Passes}

The root cause is a fundamental asymmetry in how CPUs and GPUs handle multi-token forward passes. Speculative decoding methods batch multiple candidate tokens into a single verification forward pass. On GPUs, this is nearly free: the parallel execution units absorb the additional tokens with negligible latency increase. On CPUs, the cost scales near-linearly with the number of tokens.

\begin{figure}[t]
\centering
\includegraphics[width=\linewidth]{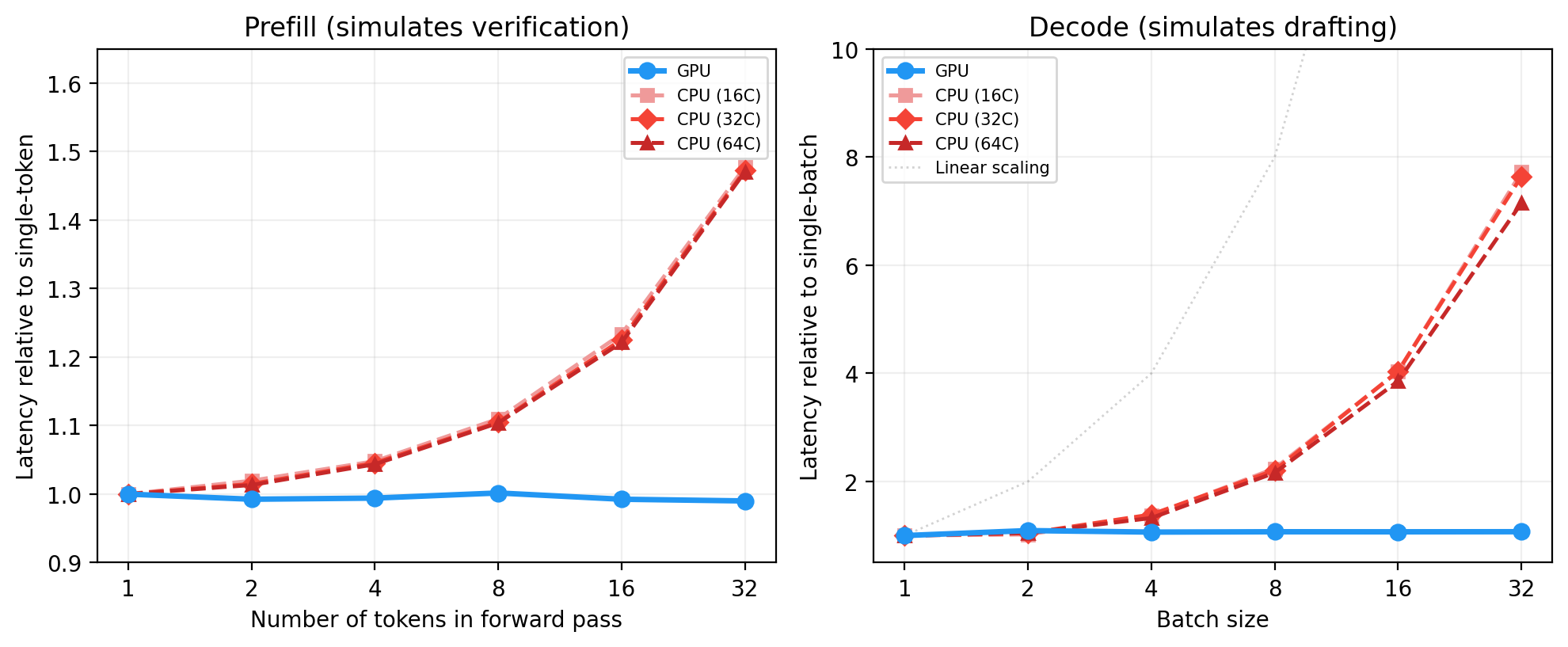}
\caption{Forward-pass latency relative to single-token baseline on Llama-3.1-8B-Instruct (FP16). \textbf{Left:} Prefill (simulates verification), processing $n$ tokens in one forward pass. GPU latency is flat regardless of $n$; CPU latency grows with $n$. \textbf{Right:} Batched decode (simulates drafting), generating one token per sequence with batch size $n$. The same asymmetry holds. GPU measurements on an \instinct; CPU measurements use NUMA-local memory on an \epyc.}
\label{fig:cpu_gpu_scaling}
\end{figure}

\cref{fig:cpu_gpu_scaling} shows this directly. On GPU, processing 32 tokens costs effectively the same as processing 1 token. On CPU with 16 cores, 32 tokens costs 1.48$\times$ a single token for prefill and 7.7$\times$ for batched decode. This means every speculative decoding method has a near-linear cost on verification that GPUs avoid entirely, while tree-based methods incur an additional cost on drafting.

We now derive the precise consequence for speculative decoding. In standard autoregressive (AR) generation, each token requires one forward pass costing $c_{\text{ar}}$. In speculative decoding, each step drafts $\gamma$ candidate tokens and then verifies them in a single forward pass. With acceptance rate $\alpha$, the expected number of accepted tokens per step is $\alpha\gamma + 1$ (including one bonus token from the verifier). The throughput ratio of speculative decoding to autoregressive is therefore:
\begin{equation}
\text{Speedup} = \frac{(\alpha\gamma + 1) \cdot c_{\text{ar}}}{c_{\text{draft}} + c_{\text{verify}}}
\label{eq:sd_speedup}
\end{equation}
where $c_{\text{draft}}$ is the total cost of generating $\gamma$ draft tokens and $c_{\text{verify}}$ is the cost of the verification forward pass over all $\gamma$ candidates. Speculative decoding is beneficial when this ratio exceeds 1, i.e., when the cost of drafting and verifying $\gamma$ tokens is less than the cost of generating $\alpha\gamma + 1$ tokens autoregressively.

The key terms decompose differently on each device. For a self-speculative method that drafts sequentially, one token at a time, using a sub-model with fraction $f$ of the full model's layers (e.g.\ LayerSkip; see \cref{sec:app_layerskip}), $c_{\text{draft}} = \gamma \cdot f \cdot c_{\text{ar}}$. This cost is proportional to $c_{\text{ar}}$ on \emph{both} CPU and GPU, since a smaller model is proportionally cheaper on either device. (For tree-based methods such as EAGLE and Medusa, $c_{\text{draft}}$ also includes tree construction and multi-head inference, which incur their own batch-size scaling penalties on CPU; see \cref{sec:app_eagle,sec:app_medusa}.) The critical difference lies in $c_{\text{verify}}$. On GPU, the verification forward pass over $\gamma + 1$ tokens costs approximately $c_{\text{ar}}$ regardless of $\gamma$, because the GPU's parallel execution absorbs the additional tokens with negligible latency increase (\cref{fig:cpu_gpu_scaling}). On CPU, the same pass costs approximately $(1 + \beta\gamma) \cdot c_{\text{ar}}$ for some $\beta > 0$, because multi-token attention scales near-linearly with the number of new tokens. Substituting:
\begin{align}
\text{Speedup}_{\text{GPU}} &\approx \frac{\alpha\gamma + 1}{f\gamma + 1} \label{eq:sd_gpu} \\
\text{Speedup}_{\text{CPU}} &\approx \frac{\alpha\gamma + 1}{f\gamma + 1 + \beta\gamma} \label{eq:sd_cpu}
\end{align}
The $\beta\gamma$ term in the CPU denominator is the verification cost. It is absent on GPU and present on CPU, and it grows with the number of draft tokens.

\subsection{LayerSkip}
\label{sec:app_layerskip}

LayerSkip~\citep{elhoushi2024layerskip} is a self-speculative method that drafts by early-exiting at layer $L_e$ (using only the first $L_e$ of $L$ transformer layers) and verifies by running the remaining layers on all draft tokens. We evaluate LayerSkip-Llama3-8B with $L_e{=}8$, $L{=}32$, and $\gamma{=}6$ draft speculations per step.

\begin{figure}[t]
\centering
\includegraphics[width=0.5\linewidth]{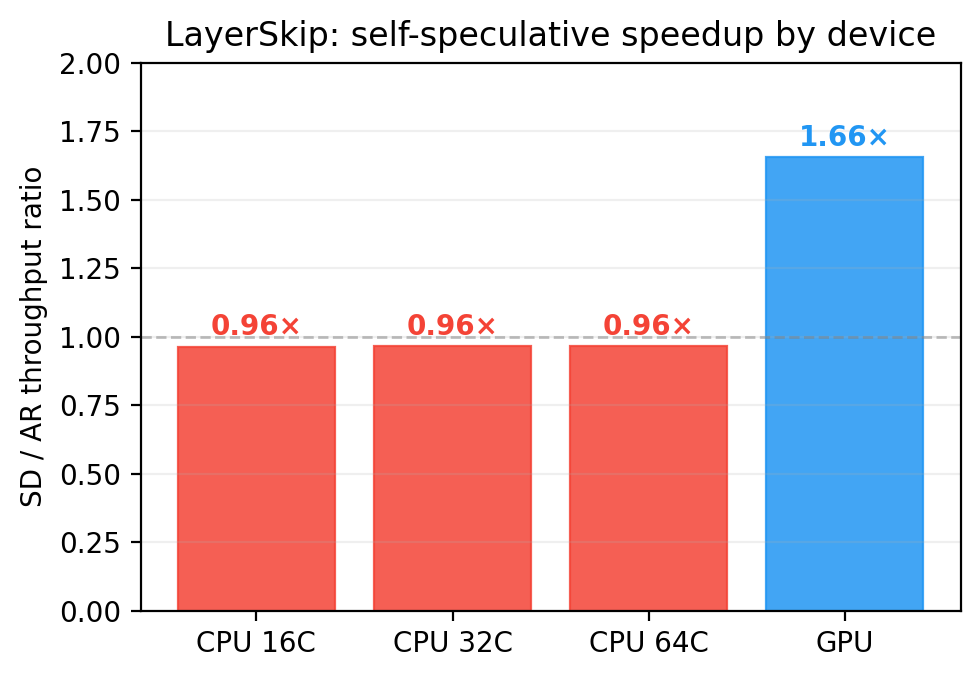}
\caption{LayerSkip SD/AR throughput ratio by device on LayerSkip-Llama3-8B (FP16). CPU shows a consistent 4\% degradation across all core counts; GPU achieves 1.66$\times$ speedup. The gap is entirely due to the verification cost asymmetry.}
\label{fig:layerskip_cpu_gpu}
\end{figure}

\cref{fig:layerskip_cpu_gpu} shows the results across CPU core counts and GPU. On CPU, self-speculative decoding achieves 0.96$\times$ of autoregressive throughput, a consistent 4\% degradation that does not improve with more cores. On GPU, the same method achieves 1.66$\times$ speedup. Our per-phase latency instrumentation pinpoints exactly where this asymmetry originates.

\paragraph{Drafting scales equally on CPU and GPU.} Each draft call runs 8/32 layers on a single token with KV cache. On CPU, one draft call costs 0.24$\times$ one AR forward; on GPU, it costs 0.22$\times$. These are nearly identical fractions, confirming that a smaller sub-model is proportionally cheaper on both devices. Six draft calls therefore cost ${\sim}1.5 \times c_{\text{ar}}$ on both CPU and GPU. This is the $f\gamma$ term in \cref{eq:sd_gpu,eq:sd_cpu}, and it contributes equally to both denominators.

\paragraph{Verification is where CPU and GPU diverge.} The verification pass reprocesses all $\gamma{+}1$ candidate tokens through the remaining 24 layers. On GPU, this costs 0.72$\times$ one AR forward (actually \emph{cheaper} than AR, because GPU parallelism absorbs the extra tokens and the early layers only process one incremental token). On CPU, the same pass costs 2.04$\times$ one AR forward, consistent with the near-linear multi-token scaling established in \cref{fig:cpu_gpu_scaling}. The throughput gains from speculative token generation are therefore negated by the disproportionate cost of multi-token verification on CPU.

\subsection{EAGLE3 and Medusa}
\label{sec:app_eagle}
\label{sec:app_medusa}

\begin{figure}[t]
\centering
\includegraphics[width=\linewidth]{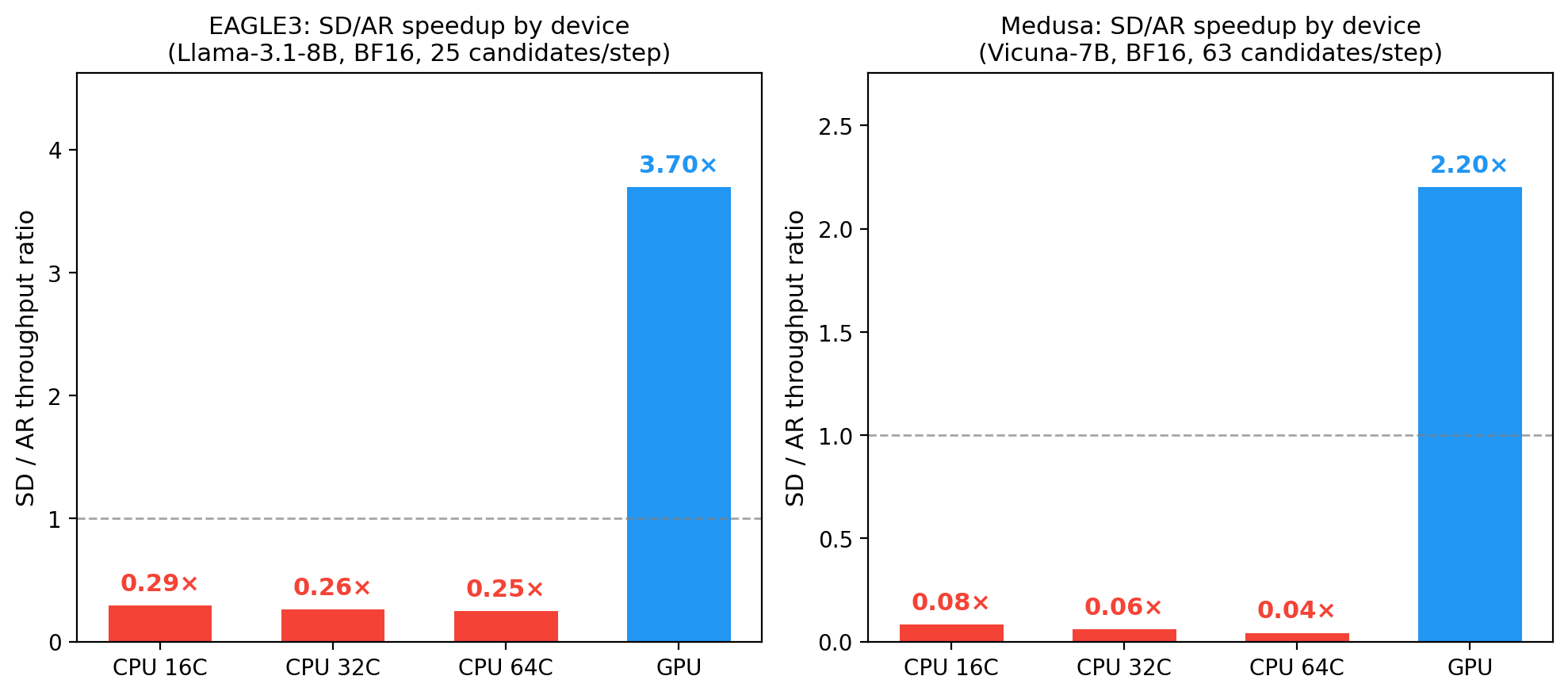}
\caption{Speculative decoding throughput ratio for EAGLE3 (Llama-3.1-8B-Instruct, BF16, MT-bench, 25 candidates/step) and Medusa (Vicuna-7B-v1.3, BF16, Spec-Bench, 63 candidates/step). Red bars (CPU) and blue bars (GPU) show the SD/AR throughput ratio; values above the dashed line indicate speedup, below indicate degradation. On GPU, both methods achieve substantial speedups (3.68$\times$ and 2.20$\times$). On CPU, both degrade severely: EAGLE3 to 0.25--0.29$\times$ and Medusa to 0.04--0.08$\times$ of autoregressive throughput.}
\label{fig:eagle_medusa}
\end{figure}

EAGLE3~\citep{li2025eagle} and Medusa~\citep{cai2024medusa} are tree-based speculative decoding methods that generate a branching tree of candidate tokens and verify all candidates in a single forward pass. The critical parameter is the tree size: Both methods use a predefined tree structure that specifies the branching pattern for candidate generation; the tree determines how many tokens are proposed and verified in each step. EAGLE3 produces 25 candidate tokens per step (max depth five), while Medusa produces 63 candidate tokens per step (max depth four). \cref{fig:eagle_medusa} reports latency per question on GPU and CPU at 16, 32, and 64 cores.

On GPU, EAGLE3 achieves 3.68$\times$ speedup on Llama-3.1-8B-Instruct (BF16, MT-bench) and Medusa achieves 2.20$\times$ on Vicuna-7B-v1.3 (BF16, Spec-Bench), consistent with published results. On CPU, both methods are dramatically slower than autoregressive generation. EAGLE3 achieves only 0.25--0.29$\times$ of AR throughput across all CPU core counts, while Medusa fares even worse at 0.04--0.08$\times$. The severity of degradation correlates directly with tree size: Medusa's 63-candidate tree requires the CPU to verify 63 tokens in a single forward pass, which scales near-linearly on CPU (\cref{fig:cpu_gpu_scaling}), making each verification step approximately 12$\times$ more expensive than a single AR step. EAGLE3's 25-candidate tree incurs a smaller but still prohibitive overhead. In both cases, adding more CPU cores provides negligible improvement (EAGLE3: 0.29$\times$ at 16C vs.\ 0.25$\times$ at 64C; Medusa: 0.08$\times$ vs.\ 0.04$\times$), confirming that the bottleneck is the per-step verification cost, not aggregate compute capacity.

\subsection{Implications for \stp}
\label{sec:app_stp_contrast}

The results above explain why \stp uses a deliberately small tree ($\text{depth}{=}3, \text{width}{=}3, \text{mode}{=}\text{narrow}$, producing 15 candidate tokens per step) compared to the 25--63 candidates used by EAGLE3 and Medusa. More importantly, \stp avoids the CPU verification bottleneck entirely: drafting occurs on the GPU using the fast prefix model, and during verification, the CPU computes only the remaining low-saliency FFN channels (not a full model forward pass). The CPU verification cost in \stp is therefore proportional to $(1{-}r) \times \dff$ rather than the full model width, and it runs concurrently with the GPU's prefix computation. This architectural difference is what allows \stp to achieve 2--8$\times$ speedup on CPU--GPU systems where GPU-centric methods like EAGLE3 and Medusa would degrade to 0.04--0.29$\times$.

\section{Comparison with Dovetail}
\label{app:dovetail}
\emph{Referenced from \cref{sec:experiments}.}

\dovetail~\citep{zhang2024dovetail} partitions a verifier across GPU and CPU memory and computes the CPU-resident portion in place rather than streaming it to the GPU. It differs from \stp in the two respects noted in \cref{sec:prelim}: it splits at layer boundaries, placing the first \texttt{ngl} decoder layers on the GPU and the remainder on the CPU, so the devices alternate within a step rather than co-execute; and its draft is a separately trained single-layer EAGLE head~\citep{li2024eagle} held on the GPU. The latter is a central limitation of \dovetail that \stp removes, as a head must be trained for every target it runs on.

We compare the two methods on Llama-2-7B-Chat and Llama-2-70B-Chat in \cref{tab:dovetail}, at the same settings as \cref{tab:main}. \dovetail draws 16 tree candidates per step against \stp's 15.

\begin{table}[t]
\caption{\stp against \dovetail at matched GPU memory. $\times$ is speedup over the same CPU-only autoregressive baseline, $\tau$ is accepted tokens per step, VRAM is the median peak across the five benchmarks in \gib. Spec-Bench, 20 samples per benchmark, 128 new tokens, 64 CPU cores.}
\label{tab:dovetail}
\centering
\scriptsize
\setlength{\tabcolsep}{3.5pt}
\begin{tabular}{@{}l l r r r r r r r r r r r r r@{}}
\toprule
 & & & \multicolumn{2}{c}{MT-B} & \multicolumn{2}{c}{HE} & \multicolumn{2}{c}{GSM} & \multicolumn{2}{c}{Alp} & \multicolumn{2}{c}{CNN} & \multicolumn{2}{c}{Mean} \\
\cmidrule(lr){4-5}\cmidrule(lr){6-7}\cmidrule(lr){8-9}\cmidrule(lr){10-11}\cmidrule(lr){12-13}\cmidrule(lr){14-15}
Target & Method & VRAM & $\times$ & $\tau$ & $\times$ & $\tau$ & $\times$ & $\tau$ & $\times$ & $\tau$ & $\times$ & $\tau$ & $\times$ & $\tau$ \\
\midrule
\multicolumn{15}{@{}l}{\emph{Temperature $t{=}0$}} \\
\multirow{2}{*}{L2-7B}  & \dovetail & 12.4 & 6.95 & 3.86 & 8.04 & 4.52 & 6.73 & 4.29 & 7.06 & 3.76 & 5.54 & 3.21 & \textbf{6.87} & 3.92 \\
                        & \stp      & 12.0 & 3.01 & 3.72 & 3.19 & 3.89 & 3.13 & 3.81 & 3.01 & 3.75 & 3.33 & 3.78 & 3.13 & 3.79 \\
\cmidrule(l){2-15}
\multirow{2}{*}{L2-70B} & \dovetail & 77.7 & 7.94 & 3.84 & 9.19 & 4.51 & 8.33 & 4.07 & 8.40 & 4.02 & 5.73 & 2.99 & \textbf{7.92} & 3.89 \\
                        & \stp      & 76.7 & 4.78 & 3.57 & 4.87 & 3.71 & 5.14 & 3.78 & 4.85 & 3.55 & 4.94 & 3.68 & 4.91 & 3.66 \\
\midrule
\multicolumn{15}{@{}l}{\emph{Temperature $t{=}0.6$}} \\
\multirow{2}{*}{L2-7B}  & \dovetail & 12.4 & 5.96 & 3.70 & 7.64 & 4.39 & 7.10 & 3.89 & 6.76 & 3.73 & 4.88 & 3.05 & \textbf{6.47} & 3.75 \\
                        & \stp      & 12.0 & 3.03 & 3.67 & 3.12 & 3.86 & 3.08 & 3.81 & 2.89 & 3.62 & 3.38 & 3.74 & 3.10 & 3.74 \\
\cmidrule(l){2-15}
\multirow{2}{*}{L2-70B} & \dovetail & 77.7 & 7.80 & 3.91 & 9.56 & 4.74 & 8.49 & 4.13 & 7.95 & 3.87 & 5.91 & 3.07 & \textbf{7.94} & 3.94 \\
                        & \stp      & 76.7 & 4.80 & 3.55 & 5.01 & 3.75 & 4.98 & 3.79 & 4.74 & 3.60 & 4.88 & 3.68 & 4.88 & 3.67 \\
\bottomrule
\end{tabular}
\end{table}

\dovetail is faster on every benchmark at both scales and both temperatures, leading by $2.19\times$ and $2.09\times$ on the 7B at $t{=}0$ and $t{=}0.6$, and by $1.61\times$ and $1.63\times$ on the 70B. Accepted tokens per step agree to within $8\%$ on the 70B and $4\%$ on the 7B, so the subnetwork draft proposes about as well as a head trained against the target; the difference is per-step latency.

Approximately $70\%$ of the performance difference arises in the draft phase. \stp drafts with the GPU-resident channel prefix of a multi-layer target, whereas \dovetail drafts with a single-layer head of under a billion parameters. At batch size one, drafting is bound by kernel dispatch rather than by arithmetic, so the overhead required grows with depth rather than with parameter count (\cref{tab:gpu_draft_speed}): such a head is not equivalent to a 1B model, since it issues one layer's kernel launches where \stp issues them for every layer of the target.

The remainder arises largely from the per-layer device crossings the decomposition requires. \stp crosses the CPU--GPU boundary once per layer against \dovetail's once per forward pass, and at a single decoded token each crossing is dominated by fixed dispatch and synchronization cost, as \cref{app:discussion_backbone} shows for the backbone in isolation. That cost is incurred on the host and cannot be overlapped with device work. The deficit therefore lies in the draft and in the overhead of kernel launches, both of which are consequences of eager execution rather than of the decomposition.

\newpage
\section*{NeurIPS Paper Checklist}

\begin{enumerate}

\item {\bf Claims}
    \item[] Question: Do the main claims made in the abstract and introduction accurately reflect the paper's contributions and scope?
    \item[] Answer: \answerYes{}
    \item[] Justification: The abstract and introduction state four contributions (saliency-based draft creation in the heterogeneous regime, a theorem bounding speculative rejection rate by local reconstruction error, the \stp method itself, and empirical validation across scales) which are supported by the proof in Appendix~A and the experimental results in Section~4.

\item {\bf Limitations}
    \item[] Question: Does the paper discuss the limitations of the work performed by the authors?
    \item[] Answer: \answerYes{}
    \item[] Justification: Section~5 (Conclusion) includes a dedicated Limitations paragraph discussing CPU-GPU transfer overhead, acceptance rate degradation at low ratios, restriction to dense architectures, and single-GPU scope.

\item {\bf Theory assumptions and proofs}
    \item[] Question: For each theoretical result, does the paper provide the full set of assumptions and a complete (and correct) proof?
    \item[] Answer: \answerYes{}
    \item[] Justification: The paper contains one formal theorem (\cref{thm:thethm}), which bounds the expected TV distance between the verifier and a draft with a single layer masked by the square root of the $\ell_2$ local reconstruction error at that layer. The Lipschitz hypothesis the bound relies on is stated explicitly in the remark immediately following the theorem, and the full proof is provided in \cref{app:proof} with all intermediate steps numbered. The exactness of the FFN decomposition (\cref{eq:ffn_split}) is a direct consequence of the column-wise linearity of the down-projection and is stated as such, not as a theorem.

    \item {\bf Experimental result reproducibility}
    \item[] Question: Does the paper fully disclose all the information needed to reproduce the main experimental results of the paper to the extent that it affects the main claims and/or conclusions of the paper (regardless of whether the code and data are provided or not)?
    \item[] Answer: \answerYes{}
    \item[] Justification: \cref{sec:experiments} specifies hardware platforms, model names, pruning method, calibration dataset, tree configuration, number of runs, and evaluation protocol. Code is available at \url{https://github.com/amd/AMD-PACE}.

\item {\bf Open access to data and code}
    \item[] Question: Does the paper provide open access to the data and code, with sufficient instructions to faithfully reproduce the main experimental results, as described in supplemental material?
    \item[] Answer: \answerYes{}
    \item[] Justification: Our code is available at \url{https://github.com/amd/AMD-PACE}. All models used are publicly available on HuggingFace. Calibration data (WikiText-2 and BigCode StarCoderData) and all evaluation benchmarks (Spec-Bench, MT-Bench, HumanEval, GSM8K, Alpaca, CNN/DailyMail) are publicly available.

\item {\bf Experimental setting/details}
    \item[] Question: Does the paper specify all the training and test details (e.g., data splits, hyperparameters, how they were chosen, type of optimizer) necessary to understand the results?
    \item[] Answer: \answerYes{}
    \item[] Justification: \cref{sec:experiments} specifies hardware, models, and tree configurations for both evaluation setups. The main results (\cref{tab:main}) use a hybrid calibration set (WikiText-2 and StarCoderData, 512 samples each at sequence length 2048), 20 samples per benchmark across five Spec-Bench tasks, 128 output tokens, with per-method configuration details (\specexec draft pairings, \texttt{max\_budget}, \subspec tree settings) reported in the Configuration paragraph. The cross-architecture sweep (\cref{tab:sweep}) uses StarCoderData-only calibration (1024 samples) with ten samples per model.

\item {\bf Experiment statistical significance}
    \item[] Question: Does the paper report error bars suitably and correctly defined or other appropriate information about the statistical significance of the experiments?
    \item[] Answer: \answerYes{}
    \item[] Justification: \cref{app:baseline_config} reports the standard error of the mean for each method, computed across the 20 prompts of each benchmark.

\item {\bf Experiments compute resources}
    \item[] Question: For each experiment, does the paper provide sufficient information on the computer resources (type of compute workers, memory, time of execution) needed to reproduce the experiments?
    \item[] Answer: \answerYes{}
    \item[] Justification: \cref{sec:experiments} specifies both hardware platforms (server with \epyc{} + \instinct{}, desktop with \ryzen{} + \radeon{}) including CPU core counts and GPU VRAM.
    
\item {\bf Code of ethics}
    \item[] Question: Does the research conducted in the paper conform, in every respect, with the NeurIPS Code of Ethics \url{https://neurips.cc/public/EthicsGuidelines}?
    \item[] Answer: \answerYes{}
    \item[] Justification: This work focuses on inference acceleration of existing open-weight models and does not raise ethical concerns beyond standard LLM deployment considerations.

\item {\bf Broader impacts}
    \item[] Question: Does the paper discuss both potential positive societal impacts and negative societal impacts of the work performed?
    \item[] Answer: \answerNA{}
    \item[] Justification: This work is a systems-level inference optimization that makes existing models more accessible on commodity hardware. It does not introduce new model capabilities or training methods that would create novel societal risks.
    
\item {\bf Safeguards}
    \item[] Question: Does the paper describe safeguards that have been put in place for responsible release of data or models that have a high risk for misuse (e.g., pre-trained language models, image generators, or scraped datasets)?
    \item[] Answer: \answerNA{}
    \item[] Justification: We do not release new models or datasets. Our method operates on existing publicly available open-weight models.

\item {\bf Licenses for existing assets}
    \item[] Question: Are the creators or original owners of assets (e.g., code, data, models), used in the paper, properly credited and are the license and terms of use explicitly mentioned and properly respected?
    \item[] Answer: \answerYes{}
    \item[] Justification: All models are cited with their original publications. Models are used under their respective open-weight licenses (Llama Community License, Apache 2.0, Gemma Terms of Use). BigCode StarCoderData is used under its OpenRAIL-M license.

\item {\bf New assets}
    \item[] Question: Are new assets introduced in the paper well documented and is the documentation provided alongside the assets?
    \item[] Answer: \answerYes{}
    \item[] Justification: Our code is released at \url{https://github.com/amd/AMD-PACE}, including scripts for model pruning, inference across all modes, and benchmark reproduction.

\item {\bf Crowdsourcing and research with human subjects}
    \item[] Question: For crowdsourcing experiments and research with human subjects, does the paper include the full text of instructions given to participants and screenshots, if applicable, as well as details about compensation (if any)? 
    \item[] Answer: \answerNA{}
    \item[] Justification: This work does not involve crowdsourcing or human subjects.

\item {\bf Institutional review board (IRB) approvals or equivalent for research with human subjects}
    \item[] Question: Does the paper describe potential risks incurred by study participants, whether such risks were disclosed to the subjects, and whether Institutional Review Board (IRB) approvals (or an equivalent approval/review based on the requirements of your country or institution) were obtained?
    \item[] Answer: \answerNA{}
    \item[] Justification: This work does not involve human subjects.

\item {\bf Declaration of LLM usage}
    \item[] Question: Does the paper describe the usage of LLMs if it is an important, original, or non-standard component of the core methods in this research? Note that if the LLM is used only for writing, editing, or formatting purposes and does \emph{not} impact the core methodology, scientific rigor, or originality of the research, declaration is not required.
    \item[] Answer: \answerNA{}
    \item[] Justification: LLMs are the subject of our inference optimization, not a tool used in the research methodology itself.

\end{enumerate}

\typeout{get arXiv to do 4 passes: Label(s) may have changed. Rerun}
\end{document}